\documentclass[11pt]{amsart}
\usepackage[T1]{fontenc}
\usepackage{upquote}
\usepackage[english]{babel}
\usepackage{graphicx,amsmath,amssymb,enumerate}
\usepackage{xcolor}
\usepackage{tikz}
\usepackage{comment}
\numberwithin{equation}{section}

\definecolor{brickred}{rgb}{0.8, 0.25, 0.33}
\definecolor{brandeisblue}{rgb}{0.0, 0.44, 1.0}
\definecolor{ceruleanblue}{rgb}{0.16, 0.32, 0.75}
\definecolor{cobalt}{rgb}{0.0, 0.28, 0.67}
\definecolor{coolblack}{rgb}{0.0, 0.18, 0.39}
\definecolor{darkblue}{rgb}{0.0, 0.0, 0.55}

\usepackage{hyperref}
\hypersetup{
    colorlinks,
    citecolor=darkblue,
    filecolor=black,
    linkcolor=darkblue,
    urlcolor=black
}

\newtheorem{theorem}{Theorem}[section]
\newtheorem{lemma}[theorem]{Lemma}
\newtheorem{proposition}[theorem]{Proposition}

\theoremstyle{remark}

\newtheorem{remark}[theorem]{Remark}

\newcommand{\cO}{\mathcal{O}}

\newcommand{\R}{\mathbb{R}}

\DeclareMathOperator{\curl}{curl}

\newcommand{\half}{\frac{1}{2}}

\title{Strong field asymptotics near a circular magnetic boundary}

\author{Mona Al Batrouni}
\address[M. Al Batrouni]{Department of Mathematics, American University of Beirut, P.O.Box 11-0236, Riad El-Solh, Beirut 1107 2020, Lebanon.}
\email{mab108@mail.aub.edu}

\author[A. Kachmar]{Ayman Kachmar}
\address[A. Kachmar]{Department of Mathematics and PDE Research Unit--Center for Advanced Mathematical Sciences, American University of Beirut, P.O.Box 11-0236, Riad El-Solh, Beirut 1107 2020, Lebanon.}
\email{ak292@aub.edu.lb}

\begin{document}

\begin{abstract}
We study the lowest eigenvalue of the magnetic Laplacian in the plane, with a piecewise constant, sign-changing magnetic field that jumps across a circle, and an Aharonov--Bohm flux at the center of the circle. In the strong field limit, we derive a three-term asymptotic expansion. This contributes to the study of magnetic steps, and complements results of Assaad--Kachmar (2022), Assaad--Helffer--Kachmar (2024), and Fournais--Helffer--Kachmar--Raymond (2023), where the first two terms were obtained for general smooth magnetic boundaries. In the circular geometry, the third term is oscillatory and depends on the flux through the quantization of angular momentum. Nevertheless, the lowest eigenvalue is eventually increasing in the field strength, for every sign-changing step and every flux. The proof rests on a non-trivial spectral inequality for the one-dimensional model. As an application, we establish eventual strong diamagnetism in a bounded domain setting, thereby complementing recent results of Giacomelli--Kachmar--Sundqvist (2026).
\end{abstract}

\maketitle

\section{Introduction}
\label{sec:introduction}

\subsection{Background and problem}

We study the magnetic Laplacian in the plane,
\((-i\nabla-b\mathbf A)^2,\)
with a coupling parameter $b\to+\infty$, which corresponds to a strong magnetic field. 
The magnetic field $B=\curl\mathbf A$ has a jump discontinuity across the unit circle $\Gamma$ centered at the origin; by scaling, the restriction to unit radius is no loss of generality (see Remark~\ref{rem:scaling}). 

The field equals $1$ in the open unit disk $\mathbb D$ and a negative constant $a$ in the exterior of $\mathbb D$.
Due to this sign change, the circle $\Gamma$ acts as an attractive magnetic boundary: in the strong field limit, the low-lying spectrum is determined, up to $\mathcal O(b^{-\infty})$, by the operator restricted to a thin neighborhood of $\Gamma$, with Dirichlet conditions on the boundary of this neighborhood. Equivalently, the ground states (and low-lying states) concentrate near $\Gamma$. This phenomenon was studied for general smooth discontinuity curves in \cite{AHK,FHKR}, and is reminiscent of boundary localization for the Neumann magnetic Laplacian in smooth domains.

The circular geometry prevents the ground states from selecting a preferred point of localization; instead, they are spread evenly along the circle. Their preferred angular momentum is encoded in the third term of the lowest eigenvalue asymptotics. This was previously observed for the Neumann magnetic Laplacian in the disk and in its exterior \cite[Theorem~5.3.1]{FH10}, and more generally under Robin boundary conditions \cite{HKN2026}. We investigate this effect for a circular magnetic boundary, which complements the results of \cite{AHK,FHKR}. We also allow for an additional flux generated by an Aharonov--Bohm point singularity at the center of the circle.

\subsection{Setting and effective model}
\label{subsec:setting}

We work in the whole plane. As usual, $(x_1,x_2)$ denote the cartesian coordinates of $x\in\mathbb R^2$, and $(r,\theta)$ denote the polar coordinates.  Set
\[
    \mathbb D:=\{x\in\mathbb R^2:\ |x|<1\},
    \qquad
    \Gamma:=\partial\mathbb D.
\]
We fix a constant $a<0$. The magnetic field is
\[
    B(x)
    :=
    \begin{cases}
        1, & 0<|x|<1,\\
        a, & |x|>1.
    \end{cases}
\]
We introduce the rotationally symmetric magnetic potential
\begin{equation}\label{eq:def-vec-pot}
    \mathbf A(x)
    =
    A_\theta(r)\,\mathbf e_\theta,
    \qquad
    r=|x|,
    \qquad
    \mathbf e_\theta=\frac{1}{r}(-x_2,x_1),
\end{equation}
where
\[
    A_\theta(r)
    :=
    \begin{cases}
        \displaystyle \frac{r}{2},
        & 0<r<1,\\[1.2ex]
        \displaystyle
        \frac{ar^2+1-a}{2r},
        & r>1.
    \end{cases}
\]
This potential is continuous across \(r=1\) and satisfies
\(\operatorname{curl}\mathbf A=B\).
The magnetic-step operators studied in
\cite{AHK,AssaadKachmar2022,FHKR} correspond to the case in which no point flux is present. To incorporate a fixed Aharonov--Bohm flux at the origin, let
\(
    \nu\in\left(-\frac12,\frac12\right]
\)
and introduce
\[
    \mathbf A_{\mathrm{AB}}(x)
    :=
    \frac{1}{|x|^2}(-x_2,x_1)
    =
    \frac{1}{r}\mathbf e_\theta,
    \qquad x\neq0.
\]
We then study the operator
\[
    (-i\nabla-b\mathbf A-\nu\mathbf A_{\mathrm{AB}})^2 .
\]
The flux $\nu$ is kept fixed while $b\to+\infty$. Only $\nu$ modulo $1$ matters, by the gauge transformation $u\mapsto e^{-i\theta}u$, which is why we restrict $\nu$ to $(-\frac12,\frac12]$.
The Aharonov--Bohm potential is curl-free away from the origin, but it is singular there.
Moreover, in the sense of distributions,
\(
    \operatorname{curl}\mathbf A_{\mathrm{AB}}
    =
    2\pi\delta_0
\),
and consequently
\[
    \operatorname{curl}\bigl(b\mathbf A+\nu\mathbf A_{\mathrm{AB}}\bigr)
    =
    b\mathbf 1_{\mathbb D}
    +
    ab\mathbf 1_{\mathbb R^2\setminus\mathbb D}
    +
    2\pi\nu\delta_0.
\]
Because of this singularity, there are several self-adjoint realizations of the corresponding magnetic Laplacian \cite{CF21}. We choose the Friedrichs self-adjoint realization defined by the quadratic form. On \(C^\infty_c(\mathbb R^2\setminus\{0\})\), consider the nonnegative
quadratic form
\[
    q_b[u]
    :=
    \int_{\mathbb R^2}
    \bigl|(-i\nabla-b\mathbf A-\nu\mathbf A_{\mathrm{AB}})u\bigr|^2\,dx.
\]
We denote by the same symbol its closure with respect to the norm
\[
    \|u\|_{q_b}^2
    :=
    \|u\|_{L^2(\mathbb R^2)}^2+q_b[u],
\quad
\text{so that}
\quad
    \operatorname{Dom}(q_b)
    =
    \overline{C^\infty_c(\mathbb R^2\setminus\{0\})}
    ^{\;\|\cdot\|_{q_b}}.
\]
This choice corresponds to the Friedrichs realization. We denote the associated self-adjoint operator by \(H(b)\). The form domain is a magnetic Sobolev space associated with an Aharonov--Bohm potential, which is discussed, for example, in \cite{KP20}.  

We denote the  ground-state energy of $H(b)$ by
\[
    \lambda_1(b;a,\nu)
    :=
    \inf\sigma\bigl(H(b)\bigr)
    =
    \inf_{\substack{u\in\operatorname{Dom}(q_b)\\u\neq0}}
    \frac{q_b[u]}{\|u\|_{L^2(\mathbb R^2)}^2}.
\]
Since \(a\) and \(\nu\) are fixed, the field \(B\), the potential \(\mathbf A\), and the operator \(H(b)\) are written without reference to them. For the same reason, we write \(\lambda_1(b;a,\nu)\) only when we want to stress the dependence on \(a\) and \(\nu\), and simply \(\lambda_1(b)\) otherwise.

The magnetic field is constant and equal to \(ab\) at infinity.
Accordingly, \(\inf\sigma_{\mathrm{ess}}\bigl(H(b)\bigr)=|a|b.\)
The low-lying spectrum below this threshold is generated by localization
near the attractive magnetic edge \(\Gamma\). Its leading behavior is
governed by the one-dimensional magnetic-step model that we now recall.
Define
\begin{equation}\label{eq:def-1D-pot}
    \sigma_a(\tau)
    :=
    \begin{cases}
        1, & \tau>0,\\
        a, & \tau<0,
    \end{cases}
\end{equation}
and, for every \(\xi\in\mathbb R\), consider
\begin{equation}\label{eq:def-1D-op}
    h_a[\xi]
    :=
    -\frac{d^2}{d\tau^2}
    +
    \bigl(\xi+\sigma_a(\tau)\tau\bigr)^2
    \qquad\text{in }L^2(\mathbb R).
\end{equation}
We denote its lowest eigenvalue by
\(
    \mu_a(\xi):=\inf\sigma\bigl(h_a[\xi]\bigr)
\)
and introduce the magnetic-step constant
\begin{equation}\label{eq:def-beta-a}
    \beta_a:=\inf_{\xi\in\mathbb R}\mu_a(\xi).
\end{equation}
It was proved in \cite{AssaadKachmar2022} that, for \(-1<a<0\), the function \(\mu_a\) has a unique global minimum attained at a point
\(\zeta_a<0\), and that this minimum is nondegenerate:
\begin{equation}\label{eq:zeta-a}
    \beta_a=\mu_a(\zeta_a),
    \qquad
    \mu_a''(\zeta_a)>0.
\end{equation}
Let \(\phi_a\) be the positive \(L^2(\mathbb R)\)-normalized ground
state of \(h_a[\zeta_a]\):
\begin{equation}\label{eq:def-phi-a}
    h_a[\zeta_a]\phi_a=\beta_a\phi_a,
    \qquad
    \|\phi_a\|_{L^2(\mathbb R)}=1.
\end{equation}
Let \(\Theta_0=\beta_{-1}\). This is the de Gennes constant, which can be defined by a family of harmonic oscillators on the half-line with Neumann boundary condition. It is known that $\Theta_0\in(\half,1)$ with the numerical value $\Theta_0\sim 0.59$ \cite{Bo07}. It follows from \cite{AssaadKachmar2022} that, for $-1<a<0$,
\begin{equation}\label{eq:beta-a-prop}
    |a|\Theta_0
    <
    \beta_a
    <
    \min\{|a|,\Theta_0\},
    \qquad
    \phi_a'(0)<0.
\end{equation}
In particular, \(\beta_a<|a|\), which ensures that the magnetic-edge
energy lies strictly below the bottom of the essential spectrum.
The first curvature coefficient associated with this model is
\begin{equation}\label{eq:def-M3(a)}
    M_3(a)
    :=
    \frac13
    \left(\frac1a-1\right)
    \zeta_a\phi_a(0)\phi_a'(0).
\end{equation}
The preceding properties imply that
\(M_3(a)<0\) for $-1<a<0.$

\subsection{Main result}
We now state the principal results in the asymmetric regime
\(-1<a<0\). The quantities \(\beta_a\), \(\zeta_a\), \(\mu_a''(\zeta_a)\), and
\(M_3(a)\) depend only on the transverse magnetic-step model. The
Aharonov--Bohm flux does not modify these quantities; its effect appears
instead in the quantization of the tangential angular momentum.

\begin{theorem}
\label{thm:main}
Let \(a\in(-1,0)\). There exist constants
\(C_0(a),C_1(a)\in\mathbb R\), depending only on \(a\), such that,
uniformly for \(\nu\in(-\frac12,\frac12]\), the following holds. Define
\[
    \Delta(b)
    :=
    \operatorname{dist}
    \left(
        \nu+\frac{b}{2}
        +\sqrt b\,\zeta_a
        +C_0(a),
        \mathbb Z
    \right).
\]
Then, as \(b\to+\infty\),
\[
    \lambda_1(b)
    =
    \beta_a b
    +
    M_3(a)\sqrt b
    +
    \frac{\mu_a''(\zeta_a)}{2}
    \bigl(\Delta(b)^2+C_1(a)\bigr)
    +
    \mathcal O(b^{-1/2}).
\]
\end{theorem}
The first two terms in Theorem~\ref{thm:main} were already identified
in the preceding literature. In the semiclassical formulation, Assaad
and Kachmar obtained the leading magnetic-step energy and the first
curvature correction in \cite[Theorem~4.5]{AssaadKachmar2022}. Under the additional assumption that the curvature has a unique nondegenerate maximum, Assaad, Helffer, and Kachmar derived a sharper expansion for the low-lying eigenvalues in \cite[Theorem~1.2]{AHK}. For a smooth closed attractive magnetic edge, the effective-operator reduction of
\cite[Theorem~1.6]{FHKR} identifies the same curvature coefficient.
In the present circular geometry, these previously known contributions
become
\[
    \beta_a b
    \qquad\text{and}\qquad
    M_3(a)\sqrt b.
\]

Since the
curvature of the circular interface is constant, no tangential
curvature mini-well is formed (unlike \cite{AHK, FHKR}). Angular-momentum quantization
then produces the distance-to-\(\mathbb Z\) contribution, while the
Aharonov--Bohm flux shifts its phase. The resulting order-one term is
therefore oscillatory as a function of \(b\). 

The three-term expansion in Theorem~\ref{thm:main} thus complements the
effective-operator construction of \cite{FHKR} by resolving the
angular quantization explicitly and providing a uniform
\(\cO(b^{-1/2})\) remainder, in the regime $-1<a<0$.

\begin{remark}[General radius]
\label{rem:scaling}
For a circle of radius \(R>0\), denote by \(\lambda_1^{R}(b;a,\nu)\) the ground-state energy of the operator obtained by replacing \(\mathbb D\) with the disk \(D(0,R)\). The dilation \(x=Ry\) maps the step potential of radius \(R\) and strength \(b\) to the step potential of radius \(1\) and strength \(bR^2\), and leaves the Aharonov--Bohm flux unchanged. Consequently,
\[
    \lambda_1^{R}(b;a,\nu)=R^{-2}\lambda_1(bR^2;a,\nu),
\]
and Theorem~\ref{thm:main} yields
\[
    \lambda_1^{R}(b;a,\nu)
    =
    \beta_a b
    +
    \frac{M_3(a)}{R}\sqrt b
    +
    \frac{\mu_a''(\zeta_a)}{2R^2}
    \bigl(\Delta_R(b)^2+C_1(a)\bigr)
    +
    \cO(b^{-1/2}),
\]
where \(\Delta_R(b)=\operatorname{dist}\bigl(\nu+\frac{bR^2}{2}+R\sqrt b\,\zeta_a+C_0(a),\mathbb Z\bigr)\).
\end{remark}

\begin{remark}[Interpretation via the total flux and semiclassical limit]
\label{rem:total-flux}
The normalized flux of the total magnetic field through \(\mathbb D\) is
\begin{equation}\label{eq:def-Phi}
    \Phi:=\frac1{2\pi}\int_\Gamma\bigl(b\mathbf A+\nu\mathbf A_{\mathrm{AB}}\bigr)\cdot dx=\frac b2+\nu .
\end{equation}
Hence \(\Delta(b)=\operatorname{dist}\bigl(\Phi+\sqrt b\,\zeta_a+C_0(a),\mathbb Z\bigr)\), so the oscillatory term depends on the field strength and the additional flux only through \(\Phi\) and \(\sqrt b\). Moreover, with \(h=b^{-1}\), one has \(H(b)=b^2\bigl(-ih\nabla-\mathbf A-h\nu\mathbf A_{\mathrm{AB}}\bigr)^2\). The limit $b\to+\infty$ is equivalent to the semiclassical limit $h\to0$ (as in \cite{AHK, AssaadKachmar2022, FHKR}), and  the Aharonov--Bohm potential enters at order \(h\), which explains why it does not affect the first two terms.
\end{remark}

\begin{remark}[The symmetric case $a=-1$]\label{rem:a=-1}
When $a=-1$, the ground state of $h_{-1}[\xi]$ is even, so that $\beta_{-1}=\Theta_0$, $\zeta_{-1}=-\sqrt{\Theta_0}$, and $M_3(-1)=0$ (see \cite{AssaadKachmar2022}). Consequently, the curvature correction of order $b^{1/2}$ vanishes, and curvature enters only at order one, through the square of the curvature of $\Gamma$. This regime was analyzed in \cite[Theorem~1.5]{FHKR} for a general smooth magnetic boundary, via a spectral reduction to an effective operator on $\Gamma$; in particular, this covers the circle. We revisit the circular case with an Aharonov--Bohm flux and derive the corresponding three-term expansion in Proposition~\ref{prop:symmetric-endpoint} through a direct analysis of the radial fiber operators.
\end{remark}

\begin{remark}[The case $a<-1$]\label{rem:other-a}

For $a<-1$, a rescaling of the normal variable reduces the problem to one of the type treated in Theorem~\ref{thm:main}. Set $\hat a:=1/a\in(-1,0)$ and $\hat b:=|a|b$. Near the circle, the rescaled normal coordinate $\tau=\hat b^{1/2}(r-1)$, which is positive outside the disk, maps the problem with parameters $(b,a)$ to the one with parameters $(\hat b,\hat a)$, with the same flux $\Phi=\nu+\frac b2$ but with the reversed orientation of the circle. The resulting three-term expansion is stated in Proposition~\ref{prop:a<-1} below.
\end{remark}

\begin{remark}[The case $a=0$]\label{rem:a=0}
When $a=0$, the magnetic field vanishes outside the disk, and the spectrum of $H(b)$ is purely essential and equal to $[0,+\infty)$. Although there are no eigenvalues in this regime, it is proved in \cite{EK} that, for large $b$, there are resonances localized near the Landau levels $(2n+1)b$, $n=0,1,2,\ldots$.
\end{remark}

\subsection{Strong diamagnetism}

One motivation behind the study of the magnetic Laplacian  comes from the analysis of phase transitions in the Ginzburg--Landau model of superconductivity \cite{FH10} (see \cite{Assaad21, AKPS19} for the Ginzburg-Landau model with a magnetic step). Linearizing the nonlinear Ginzburg-Landau equations near a normal state solution, the transition from normal to superconducting state is then related to the monotonicity of the lowest eigenvalue of the magnetic Laplacian with respect to the magnetic field parameter. Non-monotonicity of the lowest eigenvalue leads to the interesting Little--Parks effect \cite{LP62}: indefinite oscillations between the normal and superconducting states (see \cite{FPS15,  HK21, KS20, GKS2026}). Under constant magnetic field, the transition is generally monotone (see \cite{FH10, LS}). \smallskip

We say that eventual strong diamagnetism holds if there exists
\(b_0>0\) such that \( b\longmapsto\lambda_1(b)\)
is strictly increasing on \([b_0,+\infty)\). \smallskip

Our second main result establishes eventual strong diamagnetism.

\begin{theorem}\label{thm:diamagnetism}
Let \(a<0\) and fix \(\nu\in(-\frac12,\frac12]\).
Then there exists $b_0>0$ such that \(b\mapsto\lambda_1(b)\) is strictly increasing on $[b_0,+\infty)$.
\end{theorem}

The result in Theorem~\ref{thm:diamagnetism} is somewhat surprising: the abrupt change in the magnetic field (for any fixed $a<0$, no matter how small $|a|$ is) does not break the monotonicity in the sign-changing setting, even when adding a singular Aharonov--Bohm flux.

In the asymmetric case $-1<a<0$, Theorem~\ref{thm:diamagnetism} follows from Theorem~\ref{thm:main} and a spectral inequality. A difference-quotient argument yields the following
lower bound on the right derivative of $\lambda_1(b)$ (see Proposition~\ref{prop:right-derivative})
\begin{equation}\label{eq:coroallary}
    \liminf_{b\to+\infty}\lambda'_{1,+}(b)
    \geq
    \beta_a-\frac14\mu_a''(\zeta_a).
\end{equation}
Consequently, if
\begin{equation}\label{eq:corollary*}
    \beta_a-\frac14\mu_a''(\zeta_a)
    >0,
\end{equation}
then \(b\mapsto\lambda_1(b)\) is strictly increasing on a neighborhood of infinity. Note that \eqref{eq:corollary*} does not involve the singular Aharonov--Bohm flux $\nu$, which explains why the flux does not affect the diamagnetism. We will establish  \eqref{eq:corollary*} in Section~\ref{sec:sp-inequality} for every $a\in(-1,0)$ (which explains why the monotonicity survives even for small values of $|a|$). 

The inequality in \eqref{eq:corollary*}  is straightforward for $-1<a\leq -1/(2\Theta_0)$, but quite challenging for the full interval $a\in(-1,0)$:
we reduce \eqref{eq:corollary*} to an explicit inequality in the parameter $\gamma_a=-\frac{\phi_a'(0)}{\sqrt{|a|}\,\phi_a(0)}>0$, which we prove analytically for $\gamma_a\geq2$, and by a computer-assisted interval arithmetic argument for $0<\gamma_a<2$.  

The proof follows a similar line of thought in the case \(a\leq -1\); however the corresponding spectral inequality is trivial for $a\leq -1$ (see Proposition~\ref{prop:right-derivative} and the proof of Theorem~\ref{thm:diamagnetism} in Section~\ref{sec:mono}).

For $a<-1$, the same mechanism in Theorem~\ref{thm:diamagnetism} persists in bounded domains containing $\overline{\mathbb D}$, with magnetic Neumann conditions on the outer boundary; this answers, for a disk-shaped inner region, the question raised in \cite[Remark~6.7]{GKS2026} (see Proposition~\ref{prop:GKS}).

\subsection{Organization}
Section~\ref{sec:preliminaries} collects the spectral properties of the magnetic-step band function, the moment identities, and the normal-localization estimates. Section~\ref{Sec:Fourier Decomposition and localization} contains the angular decomposition and the localization of the relevant angular momenta. Section~\ref{sec:quasimodes} establishes the uniform fiber asymptotics and proves Theorem~\ref{thm:main} (along with two extensions in Propositions~\ref{prop:a<-1} and \ref{prop:symmetric-endpoint}). Section~\ref{sec:mono} is devoted to the analysis of diamagnetism and the proof of Theorem~\ref{thm:diamagnetism}, along with an application to bounded domains (see Proposition~\ref{prop:GKS}). Finally, in Section~\ref{sec:sp-inequality}, we prove \eqref{eq:corollary*}, which completes the proof of Theorem~\ref{thm:diamagnetism} in the case $-1<a<0.$ In Appendix~\ref{app:identities}, we collect integral identities. Appendix~\ref{app:code} contains the code used in the computer-assisted interval arithmetic proof.

\section{Effective model and preliminary estimates}
\label{sec:preliminaries}
This section collects the spectral and localization results needed in the subsequent analysis. We first recall the relevant properties of the
one-dimensional magnetic-step operator, including the non-degeneracy of its lowest band function. We then introduce the moment identities governing the curvature corrections. Finally, we establish the reduction of the problem to an annular neighborhood of the magnetic edge and recall the low-energy asymptotics that will be used to localize the relevant angular momenta.

Throughout this section,
\[
    a\in(-\infty,0),
    \qquad
    \nu\in\left(-\frac12,\frac12\right].
\]
Unless otherwise stated, all estimates involving the high-field parameter \(b\) are uniform with respect to \(\nu\) in this interval.

\subsection{The magnetic-step band function}
\label{subsec:band-function}
We begin by recording the spectral properties of the one-dimensional
operator $h_a[\xi]$ introduced in \eqref{eq:def-1D-op}, which governs the normal behavior near the magnetic boundary. It is the self-adjoint realization associated to the quadratic form
\[
    q_a[\xi](u)
    :=
    \int_{\mathbb R}
    \left(
        |u'(\tau)|^2
        +
        \bigl(\xi+\sigma_a(\tau)\tau\bigr)^2
        |u(\tau)|^2
    \right)\,d\tau
\]
with form domain
\[
    \mathcal B^1(\mathbb R)
    :=
    \bigl\{
        u\in H^1(\mathbb R):
        \tau u\in L^2(\mathbb R)
    \bigr\}.
\]
Since
\(
    \bigl(\xi+\sigma_a(\tau)\tau\bigr)^2
    \longrightarrow+\infty\) as 
    \(|\tau|\longrightarrow+\infty,\)
the operator \(h_a[\xi]\) has compact resolvent and its lowest eigenvalue \( \mu_a(\xi)\) is simple. We write \(\phi_{a,\xi}\) for the corresponding positive
\(L^2(\mathbb R)\)-normalized eigenfunction:
\[
    h_a[\xi]\phi_{a,\xi}
    =
    \mu_a(\xi)\phi_{a,\xi},
    \qquad
    \|\phi_{a,\xi}\|_{L^2(\mathbb R)}=1.
\]
By analytic perturbation theory \cite{Kato}, the maps
\[
    \xi\longmapsto\mu_a(\xi)
    \qquad\text{and}\qquad
    \xi\longmapsto\phi_{a,\xi}
\]
may be chosen real analytic.

The spectral properties of \(h_a[\xi]\) are naturally compared with
those of the de Gennes operator. For \(\xi\in\mathbb R\), let
\[
    h_{\mathrm{dG}}(\xi)
    :=
    -\frac{d^2}{dt^2}+(t+\xi)^2
\]
be the Neumann realization in \(L^2(\mathbb R_+)\), and denote its
lowest eigenvalue by \(\mu_{\mathrm{dG}}(\xi)\). The de Gennes constant
is defined by
\( \Theta_0
    :=
    \min_{\xi\in\mathbb R}\mu_{\mathrm{dG}}(\xi).
\)
This minimum is attained at the unique nondegenerate minimizer
\[ \xi=-\sqrt{\Theta_0}\quad
\text{and} \quad \frac12<\Theta_0<1;
\]
see, for instance, \cite[Section~3.2]{FH10}. 

When $a=-1$, $\mu_{a}(\xi)=\mu_{\rm dG}(\xi)$, and the  magnetic-step energy
\(  \beta_a\) introduced in \eqref{eq:def-beta-a} coincides with $\Theta_0$:
\[\beta_{-1}=\Theta_0.\]
The constant \(\Theta_0\)
also enters the comparison estimates for 
\(  \beta_a\) when $-1<a<0$; see \eqref{eq:beta-a-prop}. In general, a scaling argument yields
\begin{equation}\label{eq:beta-a-scaling}
\beta_a=|a|\beta_{1/a}\quad\text{for every $a<0$,}
\end{equation}
and consequently,
\begin{equation}\label{eq:beta-a<|a|}
\beta_a<|a|\quad\text{for every $a<0$.}
\end{equation}
We now suppose that $-1<a<0$. Recall that $\beta_a=\mu_a(\zeta_a)$, with $\zeta_a<0$, and with corresponding positive ground state $\phi_a$; see \eqref{eq:zeta-a} and \eqref{eq:def-phi-a}. We next introduce the reduced resolvent of $h_a[\zeta_a]$. Let
\[
    \phi_a^\perp
    :=
    \left\{
        u\in L^2(\mathbb R):
        \langle u,\phi_a\rangle_{L^2(\mathbb R)}=0
    \right\},
\]
and denote by $\Pi_a$ and $\Pi_a^\perp$ the orthogonal projections
onto $\operatorname{span}\{\phi_a\}$ and $\phi_a^\perp$,
respectively:
\[
    \Pi_a u
    :=
    \langle u,\phi_a\rangle_{L^2(\mathbb R)}\phi_a,
    \qquad
    \Pi_a^\perp:=I-\Pi_a,
    \qquad u\in L^2(\mathbb R),
\]
where $I$ denotes the identity operator on $L^2(\mathbb R)$. Since $\beta_a$ is a simple isolated eigenvalue of $h_a[\zeta_a]$,
the restriction of $h_a[\zeta_a]-\beta_a$ to $\phi_a^\perp$ is
invertible. We define the regularized resolvent by
\[
    R_a
    :=
    \left(
        \left.
        \bigl(h_a[\zeta_a]-\beta_a\bigr)
        \right|_{\phi_a^\perp}
    \right)^{-1}
    \Pi_a^\perp.
\]
In particular, \(R_a\phi_a=0.\)
The operator \(R_a\) is bounded, self-adjoint, and non-negative. 

The following identities will be used repeatedly (for a proof, see \cite[(2-11) and Proposition~2.5]{AHK}).
\begin{proposition}
\label{prop:feynman-hellmann}
Let \(a\in(-1,0)\). Then
\begin{equation}
\label{eq:first-FH-identity}
    \int_{\mathbb R}
    \bigl(\zeta_a+\sigma_a(\tau)\tau\bigr)
    |\phi_a(\tau)|^2\,d\tau
    =
    0.
\end{equation}
Furthermore,
\begin{equation}
\label{eq:second-derivative-band}
\begin{aligned}
    \mu_a''(\zeta_a)
    &=
    2
    -
    8\Bigl\langle
        \bigl(\zeta_a+\sigma_a(\tau)\tau\bigr)\phi_a,
        R_a\bigl(
            \bigl(\zeta_a+\sigma_a(\tau)\tau\bigr)\phi_a
        \bigr)
    \Bigr\rangle_{L^2(\mathbb R)}\\
    &= 2\left(\frac1a-1\right)
    \zeta_a|\phi_a(0)|^2,
\end{aligned}
\end{equation}
and 
\begin{equation}
\label{eq:second-derivative-bound}
    0<\mu_a''(\zeta_a)\leq 2.
\end{equation}
\end{proposition}
We next recall moment identities established in
\cite[Proposition~4.1]{AssaadKachmar2022}. 
For every integer \(n\geq1\), define
\begin{equation*}
M_n(a)
    =
    \int_{\mathbb R}
    \frac{1}{\sigma_a(\tau)}
    \bigl(\zeta_a+\sigma_a(\tau)\tau\bigr)^n
    |\phi_a(\tau)|^2\,d\tau.
\end{equation*}
These moments arise naturally when the magnetic Laplacian is expressed in parallel coordinates around the magnetic boundary and expanded with respect to the normal variable. In particular, \(M_3(a)\) is the coefficient of the first curvature correction.
\begin{proposition}
\label{prop:moment-identities}
Let \(a\in(-1,0)\). Then
\[
    M_1(a)=0 \quad\text{and}\quad 
    M_3(a)
    =
    \frac13
    \left(\frac1a-1\right)
    \zeta_a\phi_a(0)\phi_a'(0).
\]
\end{proposition}

\subsection{Normal localization and annular reduction}

Fix $\varepsilon\in(0,1)$ and set
\[
  \Omega_\varepsilon
  :=\bigl\{x\in\mathbb R^2:\ 1-\varepsilon<|x|<1+\varepsilon\bigr\}.
\]
Let $\widetilde H_\varepsilon(b)$ be the Dirichlet realization of
$(-i\nabla-b\mathbf A-\nu\mathbf A_{\mathrm{AB}})^2$ in $\Omega_\varepsilon$, and let
$\widetilde\lambda_1(b)=\inf\sigma(\widetilde H_\varepsilon(b))$.

\begin{proposition}
\label{prop:localization-reduction}
Let $a\in(-\infty,0)$ and $\Lambda<\min(1,|a|)$. For every $N\geq0$, there exist
$C_N,b_N>0$ such that every normalized eigenfunction $u$ of either
$H(b)$ or $\widetilde H_\varepsilon(b)$, with eigenvalue
$E_b\leq\Lambda b$, satisfies
\begin{equation}
\label{eq:agmon-localization}
 \int
 \operatorname{dist}(x,\Gamma)^N
 \left(
   |u(x)|^2
   +b^{-1}|(-i\nabla-b\mathbf A-\nu\mathbf A_{\mathrm{AB}})u(x)|^2
 \right)\,dx
 \leq C_N b^{-N/2},
\end{equation}
for $b\geq b_N$. Moreover,
\begin{equation}
\label{eq:annular-reduction}
  \lambda_1(b)
  =\widetilde\lambda_1(b)+\mathcal O(b^{-\infty}).
\end{equation}
\end{proposition}

The proof follows from a standard argument via  Agmon estimates (see \cite[Proposition~3.2]{FHKR} and 
\cite[Section~6.1]{AHK}). The
Aharonov--Bohm contribution does not affect the local estimates, since
it is gauge removable on every simply  connected subset of a neighborhood of the boundary $\Gamma$.

\begin{remark}
The notation \(\mathcal O(b^{-\infty})\) means that the corresponding quantity is
\(\mathcal O(b^{-N})\) for every \(N\in\mathbb N\). Here and below, such
estimates are uniform with respect to
\(\nu\in(-\frac12,\frac12]\).
\end{remark}

\subsection{Previously known two-term asymptotics}
\label{subsec:known-asymptotics}
We conclude this section by recording the two-term asymptotic expansion
needed to identify the angular momenta that may contribute to the
ground-state energy.

\begin{proposition}
\label{prop:known-ground-state-asymptotics}
Let \(a\in(-1,0)\). Then, as \(b\to+\infty\),
\[
    \lambda_1(b)
    =
    \beta_a b
    +
    M_3(a)b^{1/2}
    +
    o(b^{1/2}),
\]
uniformly for \(\nu\in\left(-\frac12,\frac12\right].\)
\end{proposition}
Without the Aharonov--Bohm potential, the leading magnetic-step energy and the first
curvature correction were obtained in
\cite[Theorem~4.5]{AssaadKachmar2022}. For a smooth closed attractive magnetic edge, the corresponding spectral reduction is given in
\cite[Theorem~1.6]{FHKR}, while the curvature coefficient is
identified in \cite[Lemma~7.2]{FHKR}. The addition of the Aharonov--Bohm potential does not affect the argument, since the localization is near $\Gamma$, far from the Aharonov--Bohm singularity.

\section{Angular Decomposition and Angular-Momentum Localization}
\label{Sec:Fourier Decomposition and localization}
Throughout this section, \(a<0\) is fixed and
\(\nu\in(-1/2,1/2]\). By
Proposition~\ref{prop:localization-reduction}, it suffices to analyze the
Dirichlet realization in an annular neighborhood of \(\Gamma\).
For simplicity, we suppress the dependence on the fixed parameters
\(a\), \(\nu\), and \(\varepsilon\) whenever no ambiguity can arise. In particular, all quantities indexed by the angular momentum \(m\) below also depend on \(b\) and \(\nu\), although this is not displayed. Introduce the rescaled interval and weight
\begin{equation}\label{eq:def-w}  I:=\bigl(-\varepsilon b^{1/2},\varepsilon b^{1/2}\bigr),
    \qquad
    w(t):=1-b^{-1/2}t,
\end{equation}
and, for every $m\in\mathbb Z$, set
\begin{equation}
    \xi_m:=
    \frac{m-\nu-\frac12 b}{\sqrt b}.
    \label{eq:xi-m}
\end{equation}
With $\Phi$ as in \eqref{eq:def-Phi}, $\xi_m$ can be written, up to the scaling factor $b^{-1/2}$, as the difference of the angular momentum and the flux across the unit disk:
\[\xi_m=(m-\Phi)b^{-1/2}.\]
The following lemma gives the exact angular decomposition of
$\widetilde H_\varepsilon(b)$, under the angular Fourier decomposition and the change of variable
\(t=b^{1/2}(1-r)\).
\begin{lemma}
\label{lem:angular-decomposition}
The operator \(\widetilde H_\varepsilon(b)\) is unitarily equivalent to
\[
    b\bigoplus_{m\in\mathbb{Z}}H^{(m)},
\]
where \(H^{(m)}\) is the self-adjoint operator in
\(L^2(I;w(t)\,dt)\) given by
\[
    H^{(m)}=
    -\frac{d^2}{dt^2}
    +
    \frac{b^{-1/2}}{1-b^{-1/2}t}\frac{d}{dt}  +
    \frac{1}{\bigl(1-b^{-1/2}t\bigr)^2}
    \left(
        \xi_m+\sigma_a(t)t
        -\frac{b^{-1/2}}{2}\sigma_a(t)t^2
    \right)^2,
\]
with Dirichlet boundary conditions at the endpoints of \(I\).
Moreover,
\[
    \lambda_{1}(b)
=
b\min_{m\in\mathbb Z}\lambda_1\bigl(H^{(m)}\bigr)
+\cO(b^{-\infty}).
\]
\end{lemma}
\begin{proof}
Using the rotationally symmetric magnetic potential introduced in
Subsection~\ref{subsec:setting}, we write
\(
b\mathbf A+\nu\mathbf A_{\mathrm{AB}}=\mathcal A_\theta(r)\mathbf e_\theta,
\)
where, in the annulus $\Omega_\varepsilon$,
\[
r\mathcal A_\theta(r)
=
\nu+\frac{b}{2}
-\frac{b}{2}\sigma_a(1-r)(1-r^2).
\]
Since $\mathcal A_\theta$ depends only on $r$, the operator
$\widetilde H_\varepsilon(b)$ commutes with $-i\partial_\theta$.
In polar coordinates,
\[
\widetilde H_\varepsilon(b)
=
-\frac{\partial^2}{\partial r^2}
-\frac1r\frac{\partial}{\partial r}
+\frac1{r^2}
\left(-i\frac{\partial}{\partial\theta}-r\mathcal A_\theta(r)\right)^2 .
\]
Consequently,
\[
L^2(\Omega_\varepsilon)
=
\bigoplus_{m\in\mathbb Z}
L^2\bigl((1-\varepsilon,1+\varepsilon);r\,dr\bigr)
\otimes
\operatorname{span}
\left\{\frac{e^{im\theta}}{\sqrt{2\pi}}\right\}.
\]
On the $m^{th}$ angular mode, the corresponding radial operator is
\[
\widetilde H_\varepsilon^{(m)}(b)
=
-\frac{d^2}{dr^2}
-\frac1r\frac{d}{dr}
+\frac1{r^2}
\left(
m-\nu-\frac{b}{2}
+\frac{b}{2}\sigma_a(1-r)(1-r^2)
\right)^2 ,
\]
with Dirichlet boundary conditions at $r=1-\varepsilon$ and
$r=1+\varepsilon$.
We now introduce the following change of variables
\[
t=b^{1/2}(1-r),
\qquad
r=1-b^{-1/2}t,
\qquad
I=(-\varepsilon b^{1/2},\varepsilon b^{1/2}).
\]
Notice that $w(t)>0$ on $I$, since $0<\varepsilon<1$.
Define
\[
U_b:L^2(I;w(t)\,dt)
\longrightarrow
L^2\bigl((1-\varepsilon,1+\varepsilon);r\,dr\bigr)
\]
by
\[
(U_bv)(r)
:=
b^{1/4}
v\bigl(b^{1/2}(1-r)\bigr).
\]
Using $r=w(t)$ and reversing the limits of integration, we obtain
\[
\|U_bv\|_{L^2((1-\varepsilon,1+\varepsilon);r\,dr)}^2
=
\|v\|_{L^2(I;w(t)\,dt)}^2.
\]
Therefore, $U_b$ is unitary. A direct computation shows \[
 U_b^{-1}\widetilde H_\varepsilon^{(m)}(b)U_b
=
bH^{(m)},
\]
where
\[
H^{(m)}
=
-\frac1{w(t)}\frac{d}{dt}
\left(w(t)\frac{d}{dt}\right)
+
\frac1{w(t)^2}
\left(
\xi_m+\sigma_a(t)t
-\frac{b^{-1/2}}{2}\sigma_a(t)t^2
\right)^2.
\]
Using the definition of $w(t)$ in \eqref{eq:def-w},
\[
H^{(m)}
=
-\frac{d^2}{dt^2}
+\frac{b^{-1/2}}{1-b^{-1/2}t}\frac{d}{dt}
+
\frac{1}{(1-b^{-1/2}t)^2}
\left(
\xi_m+\sigma_a(t)t
-\frac{b^{-1/2}}{2}\sigma_a(t)t^2
\right)^2.
\]
The Dirichlet conditions at $r=1\pm\varepsilon$ become the
Dirichlet conditions at the endpoints of $I$, while the transmission
conditions at $r=1$ become the corresponding matching conditions at
$t=0$. 
Taking the direct sum over $m\in\mathbb Z$, passing to the
lowest eigenvalues, and the reduction to the annulus established in
Proposition~\ref{prop:localization-reduction} yields
\[
\lambda_{1}(b)
=
\widetilde\lambda_{1}(b)+\cO(b^{-\infty})
=
b\min_{m\in\mathbb Z}\lambda_1\bigl(H^{(m)}\bigr)
+\cO(b^{-\infty}).
\]
\end{proof}

\noindent We define the set of minimizing angular momenta by
\[
    \mathcal{M}
    :=
    \operatorname*{arg\,min}_{m\in\mathbb{Z}}
    \lambda_1\!\left(H^{(m)}\right).
\]
Since the Dirichlet realization in the annulus has compact resolvent,
the set \(\mathcal{M}\) is nonempty.

\begin{lemma}\label{1st and 2nd localization}
Let $a\in(-1,0)$. There exist constants \(C_*>0\) and \(b_0>0\) such that, for every
\(b\geq b_0\), every \(\nu\in(-1/2,1/2]\), and every
\(m\in\mathcal M\),
\begin{equation*}
\left|
m-\nu-\frac{b}{2}-b^{1/2}\zeta_a
\right|
\leq C_*b^{1/4}.
\end{equation*}
\end{lemma}
\begin{proof}
Let \(m\in\mathcal M\), and let \(u_m\) be an
\(L^2(I;w(t)\,dt)\)-normalized positive ground state of \(H^{(m)}\).
Set \(E_m:=\lambda_1\bigl(H^{(m)}\bigr).\) By Lemma~\ref{lem:angular-decomposition},  Propositions~\ref{prop:localization-reduction} and \ref{prop:known-ground-state-asymptotics},
\[
E_m
=
\min_{k\in\mathbb Z}\lambda_1\bigl(H^{(k)}\bigr)
=
\frac{\widetilde\lambda_{1}(b)}{b}
=
\frac{\lambda_{1}(b)}{b}+\cO(b^{-\infty})
=
\beta_a+\cO(b^{-1/2}),
\]
uniformly for \(\nu\in(-1/2,1/2]\). In particular, \(E_m=\cO(1)\).

Choose \(s\in\bigl(\beta_a,\min(1,|a|)\bigr)\). For all sufficiently large \(b\),
one has \(E_m\leq s\). Lifting \(u_m\) to the annulus through the
unitary equivalence in Lemma~\ref{lem:angular-decomposition} gives, by Proposition~\ref{prop:localization-reduction}, for every \(N\in\mathbb N\),
\begin{equation}
\int_I \langle t\rangle^N
\left(
|u_m(t)|^2+|u_m'(t)|^2
\right)w(t)\,dt
\leq C_N,
\label{eq:fiber-moments}
\end{equation}
where $\langle t\rangle:=(1+t^2)^{1/2}$ and the constants are independent of \(m\), \(b\), and \(\nu\).
We first show that the rescaled angular momentum $\xi_m$, defined in
\eqref{eq:xi-m}, remains uniformly bounded. Set
\[
G_b(t)
:=
\sigma_a(t)t
-\frac{b^{-1/2}}{2}\sigma_a(t)t^2.
\]
Let \(\mathfrak q_m\) denote the quadratic form associated with
\(H^{(m)}\),
\[
\mathfrak q_m(u)
=
\int_I \left(|u'(t)|^2 w(t)+
\frac{1}{w(t)}
\Bigl(
\xi_m+\sigma_a(t)t
-\frac{b^{-1/2}}{2}\sigma_a(t)t^2
\Bigr)^2
|u(t)|^2\right)\,dt.
\]
Since \(u_m\) is an \(L^2(I;w(t)\,dt)\)-normalized ground state of
\(H^{(m)}\), we have
\[
E_m=\mathfrak q_m(u_m)
=
\int_I |u_m'(t)|^2w(t)\,dt
+
\int_I
\frac{(\xi_m+G_b(t))^2}{w(t)}
|u_m(t)|^2\,dt.
\]
Using elementary inequalities, we obtain
\[
E_m
\geq
\frac{|\xi_m|^2}{2}
\int_I\frac{|u_m(t)|^2}{w(t)}\,dt
-
\int_I\frac{G_b(t)^2}{w(t)}|u_m(t)|^2\,dt.
\]
Since \(w(t)\) is bounded, the normalization of \(u_m\) implies
\[
\int_I\frac{|u_m(t)|^2}{w(t)}\,dt
=
\int_I\frac{|u_m(t)|^2w(t)}{w(t)^2}\,dt
\geq
\frac{1}{(1+\varepsilon)^2}.
\]
So \eqref{eq:fiber-moments} gives
\[
E_m\geq c|\xi_m|^2-C.
\]
Since \(E_m=\mathcal O(1)\), we conclude that $|\xi_m|\leq M$ for some \(M>0\) independent of \(m\), \(b\), and \(\nu\).

We now compare the quadratic form of \(H^{(m)}\) with that of \(h_a[\xi_m]\). Extend \(u_m\) by zero outside \(I\);
the extension, still denoted by \(u_m\), belongs to \(\mathcal B^1(\mathbb R)\).
Set
\[
X_m(t):=\xi_m+\sigma_a(t)t,
\qquad
Y_b(t):=-\frac{b^{-1/2}}{2}\sigma_a(t)t^2.
\]
Since \(|\xi_m|\leq M\),
\[
\begin{aligned}
&|X_m(t)|\leq C(1+|t|),
\quad
&|Y_b(t)|\leq Cb^{-1/2}t^2,\\
&|w(t)-1|\leq Cb^{-1/2}|t|,
\quad
&\left|\frac1{w(t)}-1\right|
\leq Cb^{-1/2}|t|.
\end{aligned}\]
Therefore, using \eqref{eq:fiber-moments},
\[
\left|
\int_I (w(t)-1)|u_m'(t)|^2\,dt
\right|
\leq Cb^{-1/2},
\]
and
\[
\left|
\int_I
\left(
\frac{(X_m(t)+Y_b(t))^2}{w(t)}
-X_m(t)^2
\right)
|u_m(t)|^2\,dt
\right|
\leq Cb^{-1/2}.
\]
Consequently,
\begin{equation}
E_m
\geq
q_a[\xi_m](u_m)-Cb^{-1/2}.
\label{eq:form-comparison}
\end{equation}
The weighted normalization also gives
\[
1
=
\int_I|u_m(t)|^2w(t)\,dt
=
\int_I|u_m(t)|^2\,dt
-b^{-1/2}
\int_I t|u_m(t)|^2\,dt.
\]
By \eqref{eq:fiber-moments},
\begin{equation}
\|u_m\|_{L^2(\mathbb R)}^2
=
1+\cO(b^{-1/2}).
\label{eq:unweighted-normalization}
\end{equation}
The variational characterization of \(\mu_a(\xi_m)\), together with
\eqref{eq:form-comparison} and
\eqref{eq:unweighted-normalization}, yields
\[
E_m
\geq
\mu_a(\xi_m)-Cb^{-1/2}.
\]
After increasing \(M\), if necessary, assume that
\(\zeta_a\in(-M,M)\). Since \(\zeta_a\) is the unique nondegenerate
minimum of \(\mu_a\), compactness gives a constant \(c_a>0\) such that
\[
\mu_a(\xi)
\geq
\beta_a+c_a|\xi-\zeta_a|^2,
\qquad |\xi|\leq M.
\]
Hence,
\[
\beta_a+Cb^{-1/2}
\geq E_m
\geq
\beta_a+c_a|\xi_m-\zeta_a|^2-Cb^{-1/2},
\]
and finally, by the definition of \(\xi_m\),
\[
\left|
m-\nu-\frac{b}{2}-b^{1/2}\zeta_a
\right|
=
b^{1/2}|\xi_m-\zeta_a|\leq C_*b^{1/4},
\]
with $C_*=\sqrt{2C/c_a}$.
\end{proof}
%========================================================

\section{Quasimodes and the three-term expansion}
\label{sec:quasimodes}

The purpose of this section is to derive a three-term asymptotic expansion of the lowest eigenvalue of each fiber operator, uniformly with respect to the angular momentum and the Aharonov--Bohm flux. We then minimize the resulting expansion over the angular momenta to prove Theorem~\ref{thm:main}.
Throughout this section, \(a\in(-1,0)\) is fixed and
\(\nu\in(-1/2,1/2]\). For every \(m\in\mathbb Z\), define
\[
    \delta_m
    :=
    \sqrt b\,(\xi_m-\zeta_a)
    =
    m-\nu-\frac{b}{2}-b^{1/2}\,\zeta_a.
\]
By Lemma~\ref{1st and 2nd localization}, there exists
\(C_*>0\) such that every minimizing angular momentum \(m\)
satisfies \(|\delta_m| \leq  C_*b^{1/4}.\) We therefore derive the fiber expansion uniformly for all angular
momenta satisfying this localization condition.
For later use, set
\[
    X_a(t)
    :=
    \zeta_a+\sigma_a(t)t,
    \qquad
    A_m(t)
    :=
    \delta_m-\frac12\sigma_a(t)t^2.
\]
All the estimates below are uniform with respect to
\(\nu\in(-1/2,1/2]\), for each fixed \(a\in(-1,0)\).

\subsection{Operator and perturbation expansions}
\begin{lemma}[expansion of the operator]\label{lem:operator-expansion}
Uniformly for the angular momenta satisfying \( |\delta_m|\leq Cb^{1/4},\)
the operator \(H^{(m)}\) admits the expansion
\[
    H^{(m)}
    =
    h_0+b^{-1/2}h_1+b^{-1}h_2+\mathcal R_m,
\]
where
\begin{align*}
h_0
    &:=
    -\frac{d^2}{dt^2}+X_a(t)^2
    =h_a[\zeta_a], &&\\[0.3em]
h_1
    &:=
    \left(
        \frac{d}{dt}
        +2X_a(t)A_m(t)
        +2tX_a(t)^2
    \right), &&\\[0.3em]
h_2
    &:=
    \left(
        t\frac{d}{dt}
        +A_m(t)^2
        +4tX_a(t)A_m(t)
        +3t^2X_a(t)^2
    \right). &&
\end{align*}
Moreover, there exists \(C>0\) such that
\[
    \bigl|\mathcal R_mv(t)\bigr|
    \leq
    Cb^{-3/2}
    \left(
        |t|^2|v'(t)|
        +
        \Bigl[
            1+|t|^6+(1+|t|)\delta_m^2
        \Bigr]|v(t)|
    \right)
\]
for every sufficiently regular function \(v\) in the domain of $H^{(m)}$.
\end{lemma}
%%%%%%%%%%%%
The proof is purely computational and is omitted. It relies on expanding the weight terms as follows
\[\begin{aligned}
    \frac{1}{w(t)}
    &=
    1+b^{-1/2}t+b^{-1}t^2
    +\cO\!\left(b^{-3/2}|t|^3\right), \\
\frac{1}{w(t)^2}
    &=
    1+2b^{-1/2}t+3b^{-1}t^2
    +O\!\left(b^{-3/2}|t|^3\right).
\end{aligned}
\]
%%%Proof(Standard)%%%%%%% 
%%%%%%%%%%%%%%%%
\begin{lemma}[quasi-mode expansion]\label{lem:perturbative-coefficients}
Let \(a\in(-1,0)\), \(\nu\in(-1/2,1/2]\), and \(m\in\mathbb Z\).
Consider a function $v$ and a scalar $\mu$ expanded as follows
\[
v=v_0+b^{-1/2}v_1+b^{-1}v_2,
\qquad
\mu=\mu_0+b^{-1/2}\mu_1+b^{-1}\mu_2,
\]
where the higher-order corrections are chosen orthogonal to the ground state $\phi_a$ introduced in \eqref{eq:def-phi-a},  namely,
\[
    \langle v_j,\phi_a\rangle_{L^2(\mathbb R)}=0,
    \qquad j=1,2.
\]
Then, the equation
\[
\bigl(h_0+b^{-1/2}h_1+b^{-1}h_2\bigr)v=\mu v
\]
with the operators $h_0,h_1,h_2$ as in
Lemma~\ref{lem:operator-expansion}, admits formal solutions (modulo $\cO(b^{-3/2})$) satisfying
\[
    v_0=\phi_a,
    \qquad
    \mu_0=\beta_a,
    \qquad
    \mu_1=M_3(a).
\]
Moreover, there exist (computable) constants
\(C_0(a),C_1(a)\in\mathbb R\), depending only on \(a\), such that
\[
    \mu_2
    =
    \frac{\mu_a''(\zeta_a)}{2}
    \left[
        \bigl(\delta_m-C_0(a)\bigr)^2+C_1(a)
    \right].
\]
\end{lemma}
\begin{proof}
Substituting the formal expansions of \(v\) and \(\mu\) into
\[
\bigl(h_0+b^{-1/2}h_1+b^{-1}h_2\bigr)v=\mu v
\]
and identifying equal powers of \(b^{-1/2}\), we obtain
\begin{flalign}
(h_0-\mu_0)v_0
    &=0, &&
    \label{eq:order-zero}\\
(h_0-\mu_0)v_1
    &=(\mu_1-h_1)v_0, &&
    \label{eq:order-one}\\
(h_0-\mu_0)v_2
    &=(\mu_2-h_2)v_0+(\mu_1-h_1)v_1. &&
    \label{eq:order-two}
\end{flalign}
All scalar products below are taken in \(L^2(\mathbb R)\). For
convenience, we introduce
\[
\begin{aligned}
p_1&:=\frac{d}{dt}
       -\sigma_a(t)t^2X_a(t)
       +2tX_a(t)^2, \\
p_2&:=t\frac{d}{dt}
       -2\sigma_a(t)t^3X_a(t)
       +3t^2X_a(t)^2
       +\frac14\sigma_a(t)^2t^4.
\end{aligned}\]
In terms of these operators, the expressions in
Lemma~\ref{lem:operator-expansion} become
\[
h_1=p_1+2\delta_mX_a, \qquad
h_2=p_2
          +\delta_m\bigl(4tX_a-\sigma_a(t)t^2\bigr)
          +\delta_m^2.
\]
Since \(h_0=h_a[\zeta_a]\), equation
\eqref{eq:order-zero} yields \(v_0=\phi_a\) and
\(\mu_0=\beta_a\). The solvability condition for
\eqref{eq:order-one}, together with Propositions~\ref{prop:feynman-hellmann} and~\ref{prop:moment-identities}, gives
\[\mu_1
   =\langle\phi_a,h_1\phi_a\rangle
   =M_3(a), \qquad
v_1=-R_a(p_1\phi_a)
     -2\delta_m R_a(X_a\phi_a).
\]
Finally, the solvability condition for \eqref{eq:order-two} reads
\[
\mu_2=\langle\phi_a,h_2\phi_a\rangle
     +\langle\phi_a,(h_1-\mu_1)v_1\rangle,
   \quad
v_2=
-R_a(h_2\phi_a)+R_a\bigl((\mu_1-h_1)v_1\bigr),
\]
where the second equality follows from $R_a\phi_a=0$.

Substituting the preceding expressions into the solvability condition
and collecting terms with the same power of \(\delta_m\), we obtain
the quadratic representation
\begin{equation}
\mu_2=k_0+k_1\delta_m+k_2\delta_m^2. \label{eq:mu2-quadratic}
\end{equation}
The coefficients are given by
\begin{flalign*}
k_0
    &:=
        \left\langle \phi_a,p_2\phi_a\right\rangle
        -
        \left\langle
            \phi_a,
            p_1R_a(p_1\phi_a)
        \right\rangle, &&\\[0.4em]
k_1
    &:=\left\langle
            \phi_a,
            \bigl(4tX_a-\sigma_a(t)t^2\bigr)\phi_a
        \right\rangle
        -2\left\langle
            \phi_a,
            p_1R_a(X_a\phi_a)
        \right\rangle
        -2\left\langle
            \phi_a,
            X_aR_a(p_1\phi_a)
        \right\rangle, &&\\[0.4em]
k_2
    &:=
        1
        -4\left\langle
            X_a\phi_a,
            R_a(X_a\phi_a)
        \right\rangle. &&
\end{flalign*}
By \eqref{eq:second-derivative-band}, we obtain \(k_2>0.\) Define
\[
    C_0(a):=-\frac{k_1}{2k_2},
    \qquad
    C_1(a):=
    \frac{k_0}{k_2}-\frac{k_1^2}{4k_2^2}.
\]
The constants $C_0(a)$ and $C_1(a)$ depend only on $a$. Completing the square in
\eqref{eq:mu2-quadratic} gives
\[
    \mu_0=\beta_a,
    \quad
    \mu_1=M_3(a),
\quad
\text{and} \quad
    \mu_2
    =
    \frac{\mu_a''(\zeta_a)}{2}
    \left[
        \bigl(\delta_m-C_0(a)\bigr)^2+C_1(a)
    \right].
\]
\end{proof}

\subsection{Uniform  asymptotics}
The formal perturbation analysis of the preceding subsection identifies
the coefficients of the approximate eigenvalue. We now justify this
expansion by estimating the residual of the corresponding quasimode and
identifying the spectral point that it detects. All estimates are
uniform with respect to the angular momenta satisfying \(|\delta_m|\leq C_*b^{1/4}\), with $C_*$ the constant from Lemma~\ref{1st and 2nd localization}.
This uniformity is essential because the ground-state energy is obtained
by minimizing over the favourable angular momenta \(m\).
\begin{proposition}\label{lem:fiber-asymptotics}
Let \(a\in(-1,0)\) be fixed and let \(C_*>0\). There exist
\(b_0>0\) and \(C>0\) such that, for every \(b\geq b_0\),
every \(\nu\in(-1/2,1/2]\), and every \(m\in\mathbb Z\)
satisfying \(|\delta_m|\leq C_*b^{1/4},\)
one has
\[
    \lambda_1\bigl(H^{(m)}\bigr)
    =
    \beta_a
    +M_3(a)b^{-1/2}
    +\frac{\mu_a''(\zeta_a)}{2}b^{-1}
    \left[
        \bigl(\delta_m-C_0(a)\bigr)^2+C_1(a)
    \right]
    +\mathcal E_m,
\]
where
\[
    |\mathcal E_m|
    \leq
    Cb^{-3/2}
    \left(
        1+|\delta_m|^3
        +b^{-1/2}|\delta_m|^4
    \right).
\]
\end{proposition}

\begin{proof}
Again, we use the notation
\(\varepsilon_b:=b^{-1/2}\) and define
\[
    \Lambda_m
    :=
    \beta_a
    +
    M_3(a)\varepsilon_b
    +
    \frac{\mu_a''(\zeta_a)}{2}
    \varepsilon_b^2
    \left[
        \bigl(\delta_m-C_0(a)\bigr)^2+C_1(a)
    \right],
\]
where $C_0(a)$ and $C_1(a)$ are as in Lemma~\ref{lem:perturbative-coefficients}. Following the notation in Lemma~\ref{lem:perturbative-coefficients},
\( \Lambda_m=\mu_0+\varepsilon_b\mu_1+\varepsilon_b^2\mu_2\)
for every \(a\in(-1,0)\).
Consider the approximate eigenfunction and the truncated operator
\[
    v_m:=v_0+\varepsilon_bv_1+\varepsilon_b^2v_2
\quad \text{and} \quad
    H_{\mathrm{app}} := h_0+\varepsilon_bh_1+\varepsilon_b^2h_2,
\]
where \(v_0,v_1,v_2\) are the functions constructed in
Lemma~\ref{lem:perturbative-coefficients}. 

Thanks to Lemma~\ref{lem:operator-expansion}, we have
\begin{equation}
\begin{aligned}
    \|
        (H^{(m)}-\Lambda_m)v_m
    \|_{L^2(I;w(t)\,dt)}
    \leq
    C\varepsilon_b^3
    \left(
        1+\lvert\delta_m\rvert^3
        +\varepsilon_b\lvert\delta_m\rvert^4
    \right).
\end{aligned}
\label{eq:full-residual-estimate}
\end{equation}
It remains to impose the Dirichlet conditions at the endpoints of
\(I\). Choose
\[
    \chi\in C_c^\infty((-\varepsilon,\varepsilon)),
    \qquad
    \chi=1
    \quad\text{on }
    [-\varepsilon/2,\varepsilon/2],
\]
and set
\[
    \chi_b(t):=\chi(b^{-1/2}t),
    \qquad
    \widetilde\psi_m:=\chi_bv_m.
\]
Then $\widetilde\psi_m$ belongs to the domain of $H^{(m)}$. Since $v_m$ decays at infinity (we can verify this by Agmon estimates, for example), we obtain
\begin{equation}
\begin{aligned}
    \|
        (H^{(m)}-\Lambda_m)\widetilde\psi_m
    \|_{L^2(I;w(t)\,dt)}
    \leq
    C\varepsilon_b^3
    \left(
        1+\lvert\delta_m\rvert^3
        +\varepsilon_b\lvert\delta_m\rvert^4
    \right),
\end{aligned}
\label{eq:cutoff-residual}
\end{equation}
and
\[
\begin{aligned}
    \|v_m-v_0\|_{L^2(\mathbb R)}
    &\leq
    C\varepsilon_b
    \bigl(1+\lvert\delta_m\rvert\bigr)
    +
    C\varepsilon_b^2
    \bigl(1+\lvert\delta_m\rvert^2\bigr)
    =o(1).
\end{aligned}
\]
We apply the spectral theorem. To conclude, we also use that, 
\[
    \lambda_2(h_a[\zeta_a])-\beta_a
    >0,
\]
and that the admissibility condition 
\(\lvert\delta_m\rvert\leq C_*b^{1/4}\) yields
\[
    \lvert\xi_m-\zeta_a\rvert
    =
    \frac{\lvert\delta_m\rvert}{b^{1/2}}
    \leq
    C_*b^{-1/4}
    =
    o(1).
\]
Hence by the min-max principle, 
\begin{equation}
    \lambda_j(H^{(m)})
    =
    \lambda_j(h_a[\zeta_a])+o(1),
    \qquad
    j=1,2.
\label{eq:fiber-spectral-convergence}
\end{equation}
thereby closing the proof via the spectral theorem.
%%%%
%%%%
\end{proof}

\begin{proof}[Proof of Theorem~\ref{thm:main}]
We start with two elementary observations. Firstly, for every \(b>0\) and every
\(\nu\in(-1/2,1/2]\), one has
\[
\inf_{m\in\mathbb Z}
\bigl(\delta_m-C_0(a)\bigr)^2
=
\operatorname{dist}
\left(
    \nu+\frac{b}{2}
    +b^{1/2}\zeta_a
    +C_0(a),
    \mathbb Z
\right)^2=\Delta(b)^2\leq \frac{1}{4}.
\]
Thus, there exists a constant $L=L(a)$ such that, for all $b>0$, we have
\begin{equation}\label{eq:proof-thm1-0}
\bigl(\delta_m-C_0(a)\bigr)^2\geq 1\quad \text{if $|\delta_m|\geq L$,}
\end{equation}
and consequently,
\[\inf_{|\delta_m|\leq L}
\bigl(\delta_m-C_0(a)\bigr)^2=\inf_{m\in\mathbb Z}
\bigl(\delta_m-C_0(a)\bigr)^2.\]
Secondly, by Cauchy's inequality, we have
\begin{equation}\label{eq:bound-delta-m}
|\delta_m|^2\leq 2(\delta_m-C_0(a))^2+2C_0(a)^2.
\end{equation}
Now we use the uniform asymptotics in  Proposition~\ref{lem:fiber-asymptotics}. Uniformly for
\(|\delta_m|\leq C_*b^{1/4}\), it holds
\[
    \lambda_1\bigl(H^{(m)}\bigr)
    =
    \beta_a
    +M_3(a)b^{-1/2}
    +\frac{\mu_a''(\zeta_a)}{2}b^{-1}
    \left[
        \bigl(\delta_m-C_0(a)\bigr)^2+C_1(a)
    \right]
    +\mathcal E_m,
\]
where
\[
    \begin{aligned}
    |\mathcal E_m|
    &\leq
    Cb^{-3/2}
    \left(
        1+|\delta_m|^3
        +b^{-1/2}|\delta_m|^4
    \right)\\
    &\leq Cb^{-3/2}
    \left(
        1+C_*b^{1/4}|\delta_m|^2+
        C_*^2|\delta_m|^2
    \right).
    \end{aligned}
\]
Together with \eqref{eq:bound-delta-m}, this gives
\[
|\mathcal E_m|\leq Cb^{-5/4}\Bigl(1+\bigl(\delta_m-C_0(a)\bigr)^2\Bigr).
\]
Consequently, we obtain uniformly for  $|\delta_m|\leq C_*b^{1/4}$,
\begin{multline}\label{eq:proof-thm1-m}
    \lambda_1\bigl(H^{(m)}\bigr)
    =
    \beta_a
    +M_3(a)b^{-1/2}\\
    +\frac{\mu_a''(\zeta_a)}{2}\bigl(1+\cO(b^{-1/4})\bigr)b^{-1}
    \left[
        \bigl(\delta_m-C_0(a)\bigr)^2+C_1(a)
    \right]+\cO(b^{-5/4}).
\end{multline}
Minimizing over $m$, we get by Lemma~\ref{1st and 2nd localization},
\begin{multline}\label{eq:proof-thm1}
    \inf_{m\in\mathbb Z}\lambda_1\bigl(H^{(m)}\bigr)
    =
    \beta_a
    +M_3(a)b^{-1/2}\\
    +\frac{\mu_a''(\zeta_a)}{2}b^{-1}
    \left(\Delta(b)^2+C_1(a)
    \right)+\cO(b^{-5/4}).
\end{multline}
It remains to improve the error to $\cO(b^{-3/2})$. 
Let \(m_b\) be a minimizing angular momentum, that is
\[\lambda_1\bigl(H^{(m_b)}\bigr)=\inf_{m\in\mathbb Z}\lambda_1\bigl(H^{(m)}\bigr).\]
If $|\delta_{m_b}|\geq L$, then  by combining \eqref{eq:proof-thm1-0} and \eqref{eq:proof-thm1-m}, we obtain
\[\lambda_1\bigl(H^{(m_b)}\bigr)\geq \beta_a
    +M_3(a)b^{-1/2}
    +\frac{\mu_a''(\zeta_a)}{2}b^{-1}
    \left(
        1+C_1(a)
    \right)+\cO(b^{-5/4}), \]
    which contradicts \eqref{eq:proof-thm1}, since $\Delta(b)^2\leq \tfrac14$.
    
Now we restrict to angular momenta  satisfying $|\delta_{m}|\leq L.$  The bound for $\mathcal E_{m}$ improves to
\[|\mathcal E_{m}|\leq Cb^{-3/2},\]
and the eigenvalue asymptotics reads as
\[ \lambda_1\bigl(H^{(m)}\bigr)
    =
    \beta_a
    +M_3(a)b^{-1/2}\\
    +\frac{\mu_a''(\zeta_a)}{2}b^{-1}
    \left[
        \bigl(\delta_m-C_0(a)\bigr)^2+C_1(a)
    \right]+\cO(b^{-3/2}).\]
Minimizing over the angular momenta satisfying $|\delta_m|\leq L$ and using Lemma~\ref{lem:angular-decomposition}, we finish the proof of Theorem~\ref{thm:main}. 
\end{proof}

\subsection{The regime $a<-1$}
\label{subsec:a<-1}

So far we have assumed $-1<a<0$, so that the field is weaker in absolute value outside the disk than inside it. When $a<-1$, the roles of the two sides are exchanged: the field is stronger outside. A rescaling of the normal variable maps this regime onto the one already treated, thereby yielding the three-term expansion stated below.

\begin{proposition}[The case $a<-1$]\label{prop:a<-1}
Let $a<-1$ and $\nu\in(-\frac12,\frac12]$. Set
\[
\hat a:=\frac1a\in(-1,0),\quad \widehat\Delta(b):=\operatorname{dist}\bigl(\Phi+\sqrt{|a|b}\,\zeta_{\hat a}-C_0(\hat a),\mathbb Z\bigr),
\]
with $\Phi=\tfrac{b}{2}+\nu$ as in \eqref{eq:def-Phi}. Then, as $b\to+\infty$,
\[
\lambda_1(b;a,\nu)
=\beta_a b
-M_3(\hat a)\sqrt{|a|b}
+\frac{\mu_{\hat a}''(\zeta_{\hat a})}{2}
\Bigl(\widehat\Delta(b)^2+C_1(\hat a)\Bigr)
+\cO(b^{-1/2}).
\]
\end{proposition}
The structure of Theorem~\ref{thm:main} persists for $a<-1$. The leading term  agrees with the leading-order asymptotics in \cite[Proposition~6.1]{GKS2026} (since $\beta_a=|a|\beta_{1/a}$ by \eqref{eq:beta-a-scaling}). 

The reversed orientation, due to the applied rescaling, appears in two places: the curvature term $-M_3(\hat a)\sqrt{|a| b}$ is now positive, and the phase of the oscillatory term involves $-C_0(\hat a)$ instead of $C_0(\hat a)$. As in the case $-1<a<0$, the flux enters only through the third term, and it does so through the same quantity $\Phi$ in \eqref{eq:def-Phi}.
\begin{proof}[Proof of Proposition~\ref{prop:a<-1}]
In addition to $\hat a$ and $\widehat\Delta(b)$, we introduce the  rescaled coupling parameter $\hat b:=|a|b$, which is the strength of the magnetic field outside the disk.

In the fiber operator $H^{(m)}$ of Lemma~\ref{lem:angular-decomposition}, we substitute $\tau=-|a|^{1/2}t=\hat b^{1/2}(r-1)$. Since
\[
\sigma_a(t)\,t=|a|^{1/2}\sigma_{\hat a}(\tau)\,\tau,
\qquad
\xi_m=|a|^{1/2}\hat\xi_m,\quad \hat\xi_m:=(m-\Phi)\,\hat b^{-1/2},
\]
we obtain $b\,H^{(m)}=\hat b\,\widehat H^{(m)}$, where $\widehat H^{(m)}$ is the operator of Lemma~\ref{lem:angular-decomposition} with $(b,a,\xi_m)$ replaced by $(\hat b,\hat a,\hat\xi_m)$ and with $b^{-1/2}$ replaced by $-\hat b^{-1/2}$ in the geometric terms, reflecting the reversed orientation of the circle. 
%(The weight changes by the constant factor $|a|^{1/2}$, which does not affect the spectrum.) 
More precisely,
\[
\widehat H^{(m)}=
-\partial_\tau^2
-\tfrac{\hat b^{-1/2}}{1+\hat b^{-1/2}\tau}\partial_\tau
+\tfrac{1}{\bigl(1+\hat b^{-1/2}\tau\bigr)^2}
\left(
\hat\xi_m+\sigma_{\hat a}(\tau)\tau
+\tfrac{\hat b^{-1/2}}{2}\sigma_{\hat a}(\tau)\tau^2
\right)^2
\]
in $L^2\bigl(\hat I;\hat w(\tau)d\tau\bigr),$ where $\hat I:=(-\varepsilon\hat b^{1/2},\varepsilon\hat b^{1/2})$, and $\hat w(\tau):=1+\hat b^{-1/2}\tau$.

Set $\hat\delta_m:=m-\Phi-\sqrt{\hat b}\,\zeta_{\hat a}$ and $L:=4\tau X_{\hat a}-\sigma_{\hat a}(\tau)\tau^2$. Expanding $\widehat H^{(m)}$ as in Lemma~\ref{lem:operator-expansion}, the leading operator is still $h_{\hat a}[\zeta_{\hat a}]$, while the first two corrections become
\[
\hat h_1=-p_1+2\hat\delta_mX_{\hat a},
\qquad
\hat h_2=p_2-\hat\delta_mL+\hat\delta_m^2 .
\]
Consequently, in Lemma~\ref{lem:perturbative-coefficients}, $\mu_1$ becomes $-M_3(\hat a)$ and $k_1$ becomes $-k_1$, while $k_0$ and $k_2$ are unchanged, so that
\[
\mu_2=\frac{\mu_{\hat a}''(\zeta_{\hat a})}{2}\Bigl[\bigl(\hat\delta_m+C_0(\hat a)\bigr)^2+C_1(\hat a)\Bigr].
\]
The quasimodes of Proposition~\ref{lem:fiber-asymptotics} give $\min_m\lambda_1(\widehat H^{(m)})\le\beta_{\hat a}+C\hat b^{-1/2}$, which is the only input from Proposition~\ref{prop:known-ground-state-asymptotics} used in Lemma~\ref{1st and 2nd localization}. Hence the angular-momentum localization and the rest of Section~\ref{sec:quasimodes} apply verbatim. Minimizing over $m$ and multiplying by $\hat b$, gives the result, since $\hat b\cdot \cO(\hat b^{-3/2})=\cO(b^{-1/2})$, and $\beta_{\hat a}\hat b=\beta_a b$ by \eqref{eq:beta-a-scaling}.
\end{proof}

\subsection{The symmetric case $a=-1$}
\label{subsec:a=-1}

When $a=-1$, the magnetic field changes sign across the circle with the same intensity on both sides, and the transverse operator becomes
\[
h_{-1}[\xi]=-\frac{d^2}{d\tau^2}+(\xi+|\tau|)^2 .
\]
Its potential is even, so the curvature correction of order $b^{1/2}$ and the linear term in the oscillatory part both vanish. This regime was analyzed for a general smooth magnetic boundary in \cite[Theorem~1.5]{FHKR}. For the circle with an Aharonov--Bohm flux, the analysis of Sections~\ref{Sec:Fourier Decomposition and localization} and~\ref{sec:quasimodes} gives the following three-term expansion with an $\cO(b^{-1/2})$ remainder.

\begin{proposition}[The case $a=-1$]\label{prop:symmetric-endpoint}
Let $\nu\in(-\frac12,\frac12]$ and set
\[
\Delta_{-1}(b):=\operatorname{dist}\bigl(\Phi-\sqrt{\Theta_0 b},\mathbb Z\bigr),
\]
with $\Phi=\frac b2+\nu$ as in \eqref{eq:def-Phi}. Then, as $b\to+\infty$,
\[
\lambda_1(b;-1,\nu)
=\Theta_0 b
+\frac{\mu_{-1}''(\zeta_{-1})}{2}\,\Delta_{-1}(b)^2
+c_{\mathrm{sym}}
+\cO(b^{-1/2}),
\]
where $c_{\mathrm{sym}}:=\langle\phi_{-1},p_2\phi_{-1}\rangle-\langle\phi_{-1},p_1R_{-1}(p_1\phi_{-1})\rangle$, $R_{-1}$ is the regularized resolvent and $p_1,p_2$ are as in the proof of Lemma~\ref{lem:perturbative-coefficients} evaluated at $a=-1$.
\end{proposition}

\begin{proof}
Since the potential of $h_{-1}[\xi]$ is even, its ground state is even, and its restriction to $\mathbb R_+$ is the ground state of the de Gennes operator $h_{\mathrm{dG}}(\xi)$ with Neumann condition. Hence $\mu_{-1}(\xi)=\mu_{\mathrm{dG}}(\xi)$, so that $\beta_{-1}=\Theta_0$, and the minimum is attained at the unique nondegenerate point $\zeta_{-1}=-\sqrt{\Theta_0}$ \cite[Section~3.2]{FH10}. Like in Proposition~\ref{prop:feynman-hellmann}, the argument in \cite[Proposition~2.5]{AHK} applies verbatim giving $1-4\langle X_{-1}\phi_{-1},R_{-1}(X_{-1}\phi_{-1})\rangle=\frac12\mu_{-1}''(\zeta_{-1})>0$.

By Proposition~\ref{prop:localization-reduction} and Lemma~\ref{lem:angular-decomposition}, the quasimodes of Proposition~\ref{lem:fiber-asymptotics} give $\min_m\lambda_1(H^{(m)})\le\Theta_0+Cb^{-1/2}$, which is the input needed in Lemma~\ref{1st and 2nd localization}. Hence the analysis of Section~\ref{sec:quasimodes} applies with $a=-1$.

Since $X_{-1}$ and $\phi_{-1}$ are even and the regularized resolvent $R_{-1}$ preserves parity, the functions $p_1\phi_{-1}$ and $L\phi_{-1}$, with $L=4\tau X_{-1}-\sigma_{-1}(\tau)\tau^2$, are odd. Consequently, in Lemma~\ref{lem:perturbative-coefficients}, we have $\mu_1=M_3(-1)=0$ and $k_1=0$, so that
\[
\mu_2=c_{\mathrm{sym}}+\frac{\mu_{-1}''(\zeta_{-1})}{2}\,\delta_m^2,
\qquad
\delta_m=m-\Phi+\sqrt{\Theta_0 b}.
\]
Minimizing over $m$ and noticing that $\inf_m\delta_m^2=\Delta_{-1}(b)^2$, gives the result.
\end{proof}

The constant $c_{\mathrm{sym}}$ corresponds to the universal constant appearing in the effective operator of \cite[Theorem~1.5]{FHKR}, evaluated for the circle.

%====================================================

\section{Eventual monotonicity}
\label{sec:mono}
In this section, we use the eigenvalue expansion established above to
study the eventual monotonicity of \(b\mapsto\lambda_{1}(b)\).
Since the oscillatory term involves the distance to the integers and
the lowest eigenvalue is obtained by minimizing over the angular
momenta, the asymptotic expansion cannot be differentiated directly.
Nevertheless, a generic argument due to Fournais and Helffer \cite[Section~2, Eq. (2.7)]{FH-cmp}, based on analytic perturbation theory and the min--max principle, allows one to bound the right derivative of $\lambda_1(b)$ from below by difference quotients. Combined with the three-term expansions in Theorem~\ref{thm:main} (see also Propositions~\ref{prop:a<-1} and \ref{prop:symmetric-endpoint}), this yields (see Proposition~\ref{prop:right-derivative}) a lower bound on the right derivative $\lambda'_{1,+}(b)$, in which the oscillatory term contributes only through the slope of the flux $\Phi=\nu+\frac b2$.

Instead of relying on first order perturbation theory, we present an elementary justification for the existence of the right-derivative. Fixing $b_0$ sufficiently large, for $t\geq b_0$, let $\psi_t$ be a normalized ground state of $H(t)$. By Proposition~\ref{prop:localization-reduction} and $|\mathbf A(x)|\le C(1+\operatorname{dist}(x,\Gamma))$, there exists $K>0$ such that $\|\mathbf A\psi_t\|^2\leq K$ for all $t\geq b_0$. In particular, $\psi_t$ belongs to the form domain of $H(b)$ for every $b$, and the quadratic function in $b$, 
\[F_t(b):=\int_{\mathbb R^2}|(-i\nabla-b\mathbf A-\nu\mathbf A_{\mathrm{AB}})\psi_t|^2dx-Kb^2,\]
is concave since the coefficient of $b^2$ is non-positive. By the min-max principle, for $b\geq b_0$, 
\[\lambda_1(b)=\inf_{t\geq b_0} \int_{\mathbb R^2}|(-i\nabla-b\mathbf A-\nu\mathbf A_{\mathrm{AB}})\psi_t|^2dx\]
hence $b\mapsto\lambda_1(b)-Kb^2$ is concave on $[b_0,+\infty)$, as an infimum of concave functions, and the existence of the right-derivative, $\lambda'_{1,+}(b)$ on $(b_0,+\infty)$,  follows. 

\begin{proposition}\label{prop:right-derivative}
Let $a<0$ and $\nu\in(-\frac12,\frac12]$. Then
\[
\liminf_{b\to+\infty}\lambda'_{1,+}(b)\ \ge\ \begin{cases}
    \beta_a-\frac14\,\mu_{a}''(\zeta_{a}),&\text{if $-1< a<0$},\\
    \Theta_0-\frac14\,\mu_{-1}''(\zeta_{-1}),&\text{if $a=-1$},\\
    \beta_a-\frac14\,\mu_{1/a}''(\zeta_{1/a}),&\text{if $a<-1$}.
\end{cases}
\]
\end{proposition}
\begin{proof}
By concavity of the function $\lambda_1(b)-Kb^2$, the slopes of its  chords to the right of $b$ do not exceed its right-derivative. Thus,
\[
\lambda'_{1,+}(b)\ \ge\ \frac{\lambda_1(b+\epsilon)-\lambda_1(b)}{\epsilon}-K\epsilon,
\]
for $b$ large and every $\epsilon>0$; it is worth mentioning that  the constant $K$ is independent of $b$ and $\epsilon$.

Let $a_*=\begin{cases}a&\text{if }-1\leq a<0,\\
1/a&\text{if }a<-1\end{cases}$ and $\kappa:=\mu_{a_*}''(\zeta_{a_*})$. The three-term expansion of $\lambda_1(b)$ reads as (see Theorem~\ref{thm:main}, Proposition~\ref{prop:a<-1}, and Proposition~\ref{prop:symmetric-endpoint})
\[
\lambda_1(b)=\beta_ab+c_1\sqrt b+\frac{\kappa}{2}\bigl(\Delta_*(b)^2+c_4\bigr)+\cO(b^{-1/2}),
\]
where 
\[\Delta_*(b):=\operatorname{dist}\bigl(\Phi_*(b),\mathbb Z\bigr),\quad \Phi_*(b):=\nu+\frac b2+c_2\sqrt b+c_3,\]
and $c_1,c_2,c_3,c_4$ are constants depending on $a$. Thus
\[\frac{\lambda_1(b+\epsilon)-\lambda_1(b)}{\epsilon}\geq \beta_a+\frac{\kappa}{2\epsilon}\bigl(\Delta_*(b+\epsilon)^2-\Delta_*(b)^2\bigr)+o(1)\quad (b\to+\infty).\]
Since $0\le\Delta_*\le\frac12$ and $\operatorname{dist}(\cdot,\mathbb Z)$ is $1$-Lipschitz,
\[
\Delta_*(b+\epsilon)^2-\Delta_*(b)^2
\ \ge\ -\bigl|\Phi_*(b+\epsilon)-\Phi_*(b)\bigr|=-\frac \epsilon2+o(1).
\]
To conclude, take $\liminf_{b\to+\infty}$ first to get $\liminf_{b\to+\infty}\lambda'_{1,+}(b)\ge\beta_a-\frac{\kappa}{4}-K\epsilon$, then let $\epsilon\to0^+$, which gives the claim (recall that $\beta_{-1}=\Theta_0$).
\end{proof}

\begin{proof}[Proof of Theorem~\ref{thm:diamagnetism}]
It suffices to show that $\liminf_{b\to+\infty}\lambda'_{1,+}(b)>0$. In particular, this is the case if we establish positivity of the lower bound given in Proposition~\ref{prop:right-derivative}.

\paragraph{\bf Case $a<-1$.}
Since $1/a\in(-1,0)$, we get by \eqref{eq:beta-a-prop} and \eqref{eq:beta-a-scaling} that
\[
\beta_a=|a|\,\beta_{1/a}\ >\ \Theta_0 .
\]
Together with $\mu_{1/a}''(\zeta_{1/a})\le2$ from Proposition~\ref{prop:feynman-hellmann}, this gives
\[
\beta_a-\frac14\,\mu_{1/a}''(\zeta_{1/a})\ >\ \Theta_0-\frac12\ >\ 0 .
\]

\paragraph{\bf Case $a=-1$.}
The bound $0<\mu_{-1}''(\zeta_{-1})\le2$ from Proposition~\ref{prop:feynman-hellmann}, which holds at $a=-1$ as noted in the proof of Proposition~\ref{prop:symmetric-endpoint}, gives
\[
\Theta_0-\frac14\,\mu_{-1}''(\zeta_{-1})\ \ge\ \Theta_0-\frac12\ >\ 0 .
\]

\paragraph{\bf Case $-1<a<0$.}
Here the required positivity, $\beta_a-\frac14\,\mu_a''(\zeta_a)>0$, is a genuine spectral inequality for the one-dimensional model. We establish it in Section~\ref{sec:sp-inequality} below, which completes the proof.
\end{proof}

Before proceeding to prove
\[\beta_a-\frac14\,\mu_a''(\zeta_a)>0\quad\text{for $-1<a<0$,}\]
we discuss one application regarding a question raised in \cite[Remark~6.7]{GKS2026}.

\subsection*{Application}
Let $U$ be a smooth bounded domain in $\mathbb R^2$. In \cite{GKS2026}, the magnetic Laplacian is considered in $U$ with magnetic Neumann boundary conditions on $\partial U$, and with a magnetic field equal to $b$ in a relatively compact  subdomain $V$ of $U$, and to $ab$ in $U\setminus\overline V$. When $a<-1$, the ground states concentrate near the interface $\partial V$ \cite[Lemma~6.4]{GKS2026}. The question of eventual monotonicity was left open for $a<-1$; when $V$ is a disk, it was pointed out in \cite[Remark~6.7, item 2]{GKS2026} that it requires a three-term expansion whose oscillatory term was missing. We settle this question when $V$ is a disk (with no loss of generality, we take $V=\mathbb D$).\medskip

Suppose that $\overline{\mathbb D}\subset U$. We denote by $\lambda_1^U(b)$ the ground-state energy of $(-i\nabla-b\mathbf A)^2$ in $U$, with magnetic Neumann boundary conditions on $\partial U$. We assume that $U$ is simply connected, so the choice of gauge does not affect $\lambda_1^U(b)$. Thus, this is the setting of \cite{GKS2026} with $V=\mathbb D$.

\begin{proposition}\label{prop:GKS}
Let $a<-1$. Then
\[
\lambda_1^U(b)=\beta_a b
-M_3(\hat a)\sqrt{|a|b}
+\frac{\mu_{\hat a}''(\zeta_{\hat a})}{2}
\Bigl(\widehat\Delta(b)^2+C_1(\hat a)\Bigr)
+\cO(b^{-1/2}),
\]
where $\hat a=1/a$ and $\widehat\Delta(b)=\operatorname{dist}\bigl(\tfrac{b}{2}+\sqrt{|a|b}\,\zeta_{\hat a}-C_0(\hat a),\mathbb Z\bigr)$.

Furthermore, there exists $b_0>0$ such that $b\mapsto\lambda_1^U(b)$ is strictly increasing on $[b_0,+\infty)$.
\end{proposition}

\begin{proof}
Recall that $\lambda_1(b)$ is the lowest eigenvalue of $(-i\nabla-b\mathbf A)^2$ in $\mathbb R^2$ (we are taking $\nu=0$ here). The Agmon estimates\footnote{Note that $\beta_a<\min(1,|a|\Theta_0)$, so the interface energy lies below the bulk energy in $\mathbb D$ and the boundary energy at $\partial U$.} of Proposition~\ref{prop:localization-reduction} hold for the ground states in $U$ (see \cite[Lemma~6.4]{GKS2026}). Consequently, both $\lambda_1^U(b)$ and $\lambda_1(b)$ coincide up to $\cO(b^{-\infty})$. The three-term expansion then follows from Proposition~\ref{prop:a<-1} (for $\nu=0$).

For the monotonicity, the proof of Proposition~\ref{prop:right-derivative} applies verbatim in $U$. In particular,
\[
\liminf_{b\to+\infty}\partial_b^+\lambda_1^U(b)\ \ge\ \beta_a-\frac14\,\mu_{\hat a}''(\zeta_{\hat a})\ >\ \Theta_0-\frac12\ >\ 0,
\]
where $\partial_b^+$ denotes the operator of right differentiation, and the positivity was established in the proof of Theorem~\ref{thm:diamagnetism} for $a<-1$.
\end{proof}

The assumption $a<-1$ is essential. For $-1<a<0$, the outer boundary wins, since $|a|\Theta_0<\beta_a$, and the ground states concentrate near $\partial U$ instead of $\Gamma$, see \cite[Theorem~3.3]{GKS2026}. The case $a=-1$ is more subtle, since the interface and the outer boundary have the same leading energy $\Theta_0b$, and the localization is decided at lower order. We do not discuss this regime here. 

\section{A Spectral Inequality}\label{sec:sp-inequality}
The purpose of this section is to establish the spectral inequality
\begin{equation}\label{eq:spect-ineq}
\beta_a>\tfrac14\mu_a''(\zeta_a)
\end{equation}
for all $a\in(-1,0)$.

The existing estimates in Section~\ref{sec:preliminaries} yield \eqref{eq:spect-ineq}  for
$a$ close to $-1$.

\begin{proposition}\label{lem:Da-near-minus-one}
If
\(
-1<a\le -\frac{1}{2\Theta_0},
\) then \eqref{eq:spect-ineq} holds.
\end{proposition}
\begin{proof}
By \eqref{eq:beta-a-prop} and Proposition~\ref{prop:feynman-hellmann}, $\beta_a-\tfrac14\mu_a''(\zeta_a)>|a|\Theta_0-\tfrac12\geq 0$, when $-1<a\le-\frac{1}{2\Theta_0}$.
\end{proof}

It remains to establish \eqref{eq:spect-ineq} for
\(
-\frac{1}{2\Theta_0}<a<0,\) which is the condition we assume hereafter. As in \cite{AssaadKachmar2022}, we exploit a relationship to a Robin problem. We set
\begin{equation}\label{eq:gamm-a}
\gamma_a:=
-\frac{\phi_a'(0)}
{\sqrt{|a|}\,\phi_a(0)},\quad \omega(y):=
\frac{\phi_a(-y/\sqrt{|a|})}{\phi_a(0)}.
\end{equation}
Note that $\gamma_a>0$ by \eqref{eq:beta-a-prop}. Furthermore, the function $\omega$ is an eigenfunction of a shifted harmonic oscillator with Robin boundary condition at the origin,
\begin{equation}\label{eq:omega-a}
\begin{cases}
-\omega''(y)
+\left(y+\frac{\zeta_a}{\sqrt{|a|}}\right)^2\omega(y)
=\frac{\beta_a}{|a|}\omega(y),&y>0,\\
\omega(0)=1,\qquad
\omega'(0)=\gamma_a.
\end{cases}
\end{equation}

We prove a necessary and sufficient condition for \eqref{eq:spect-ineq}.

\begin{lemma}\label{lem:Da-reduction}
Let $a\in(-1,0)$. Then, \eqref{eq:spect-ineq} holds if and only if
\begin{equation}\label{eq:spect-ineq-eq}
\frac{\sqrt{|a|}}{\phi_a(0)^2}
\int_0^\infty\phi_a(t)^2\,dt
+\int_0^\infty\omega(y)^2\,dy
>
-\frac{(1+|a|)\zeta_a}
{2\beta_a\sqrt{|a|}}.
\end{equation}
\end{lemma}
\begin{proof}
Since $\phi_a$ is normalized in $L^2(\R)$,
\[\int_{-\infty}^0|\phi_a(\tau)|^2d\tau+\int_0^{+\infty}|\phi_a(t)|^2dt=1.\]
The change
of variable, $\tau=-y/\sqrt{|a|}$, yields
\begin{equation}\label{eq:half-line-normalization}
\frac{\sqrt{|a|}}{\phi_a(0)^2}
=
\frac{\sqrt{|a|}}{\phi_a(0)^2}
\int_0^\infty\phi_a(t)^2\,dt
+\int_0^\infty\omega(y)^2\,dy.
\end{equation}
To conclude, note that by Proposition~\ref{prop:feynman-hellmann},
\[
\beta_a-\tfrac14\mu''_a(\zeta_a)>0
\quad\Longleftrightarrow\quad
\frac{\sqrt{|a|}}{\phi_a(0)^2}
>
-\frac{(1+|a|)\zeta_a}
{2\beta_a\sqrt{|a|}}.
\]
\end{proof}
We will prove that \eqref{eq:spect-ineq-eq} holds in Propositions~\ref{lem:large-gamma-positivity} and \ref{lem:bounded-large-gamma}. With this in hand, we obtain the desired spectral inequality in \eqref{eq:spect-ineq} for $-1<a<0$.\smallskip

The following identities will be helpful in controlling the integral of $\phi_a$ in Lemma~\ref{lem:Da-reduction}.
\begin{lemma}\label{lem:identites}
Let $a\in(-1,0)$. The following identities hold for the eigenfunction $\phi_a$,
\begin{equation}\label{eq:half-line-moment}
\int_0^\infty(t+\zeta_a)\phi_a^2\,dt
=0,
\end{equation}
and
\begin{equation}\label{eq:half-line-kinetic}
\int_0^\infty|\phi_a'|^2\,dt
=
\frac{\beta_a}{2}
\int_0^\infty\phi_a^2\,dt
-\frac34\phi_a'(0)\phi_a(0).
\end{equation}
\end{lemma}
\begin{proof}
Let $r_a:=\frac{\phi_a'(0)}{\phi_a(0)}$. We have  $r_a<0$  by \eqref{eq:beta-a-prop}, and by \cite[Equation~(3.10)]{AssaadKachmar2022}, $r_a$ satisfies the identity
\begin{equation}\label{eq:lemma54-boundary}
\zeta_a^2=\beta_a+r_a^2.
\end{equation}
Integration by parts yields
\[\begin{gathered}\int_0^{+\infty}\phi_a''(t)\phi_a'(t)dt=\tfrac12(\beta_a-\zeta_a^2)|\phi_a(0)|^2,\\
\int_0^{+\infty}\phi_a(t)\phi_a'(t)dt=-\tfrac12|\phi_a(0)|^2,\\
\int_0^{+\infty}(t+\zeta_a)^2\phi_a(t)\phi_a'(t)dt=-\int_0^{+\infty}(t+\zeta_a)\phi_a(t)^2dt-\tfrac12\zeta_a^2|\phi_a(0)|^2.\end{gathered}\]
Consequently, multiplying
\[
-\phi_a''(t)+(t+\zeta_a)^2\phi_a(t)
=\beta_a\phi_a(t)
\]
by $\phi_a'(t)$ and integrating over $\R_+$, we obtain \eqref{eq:half-line-moment}.

Multiplication by $\phi_a$ gives
\[
\int_0^\infty|\phi_a'|^2\,dt
+\int_0^\infty(t+\zeta_a)^2\phi_a^2\,dt
=
\beta_a\int_0^\infty\phi_a^2\,dt
-\phi_a'(0)\phi_a(0).
\]
Multiplication by $t\phi_a'$, followed by integration
by parts and \eqref{eq:half-line-moment}, gives
\[
\int_0^\infty|\phi_a'|^2\,dt
-3\int_0^\infty(t+\zeta_a)^2\phi_a^2\,dt
+\beta_a\int_0^\infty\phi_a^2\,dt
=0.
\]
Combining these identities yields \eqref{eq:half-line-kinetic}.
\end{proof}

We provide lower bounds on the integral of $\phi_a^2$ on the positive line and  on $\beta_a$. The lower bound on $\beta_a$ (see \eqref{eq:prop-beta-a-improved}) is stronger than the one in \eqref{eq:beta-a-prop} from \cite{AssaadKachmar2022}. These bounds will be used later to verify the sufficient condition in Lemma~\ref{lem:Da-reduction}.

\begin{lemma}\label{lem:inequalities}
Let $a\in(-1,0)$. Then the following holds,
\begin{equation}\label{eq:half-line-mass}
\frac{1}{\phi_a(0)^2}
\int_0^\infty\phi_a^2\,dt
\geq
\frac{2}{3}\cdot\frac{\phi'_a(0)-\zeta_a\phi_a(0)}{\beta_a\phi_a(0)},
\end{equation}
and
\begin{equation}\label{eq:prop-beta-a-improved}
\tanh\left(
\operatorname{arctanh}\Theta_0
+\frac12\operatorname{arsinh}\gamma_a
\right)
\leq\frac{\beta_a}{|a|}<1.
\end{equation}
\end{lemma}
\begin{proof}
Noting that
\[
1
=-2\int_0^\infty\frac{\phi_a(t)\phi_a'(t)}{|\phi_a(0)|^2}\,dt,
\]
we obtain by the Cauchy--Schwarz inequality:
\[1\leq 4\left(\int_0^{+\infty}\frac{\phi_a(t)^2}{\phi_a(0)^2}dt\right)\left(\int_0^{+\infty}\frac{\phi_a'(t)^2}{\phi_a(0)^2}dt\right). \]
Using  \eqref{eq:half-line-kinetic}, we get
\[
2\beta_a
\left(
\int_0^\infty
\frac{\phi_a(t)^2}{\phi_a(0)^2}\,dt
\right)^2
-3r_a
\int_0^\infty
\frac{\phi_a(t)^2}{\phi_a(0)^2}\,dt
-1
\geq0,
\]
where $r_a=\phi_a'(0)/\phi_a(0)<0$.
By completing the square, we have
\[
\int_0^\infty
\frac{\phi_a(t)^2}{\phi_a(0)^2}\,dt
\geq
\frac{2}{\sqrt{9r_a^2+8\beta_a}-3r_a}.
\]
This yields \eqref{eq:half-line-mass} since by  \eqref{eq:lemma54-boundary},
$8\beta_a+9r_a^2<9\zeta_a^2$, and consequently
\[
\frac{2}{\sqrt{9r_a^2+8\beta_a}-3r_a}
\geq \frac{2}{-3\zeta_a-3r_a}=\frac{2(r_a-\zeta_a)}{3\beta_a}.
\]
Now we proceed in proving the second inequality in Lemma~\ref{lem:inequalities}. We recall the shifted harmonic oscillator on a half axis with Robin boundary condition \cite{kachmar2006}.
Let $\lambda(\gamma,\xi)$ denote the lowest
eigenvalue of
\[
-\frac{d^2}{dy^2}+(y+\xi)^2
\quad\text{in }L^2(\mathbb R_+),
\qquad
u'(0)=\gamma u(0),
\]
and set
\[
\Theta(\gamma):=
\inf_{\xi\in\mathbb R}\lambda(\gamma,\xi)=\lambda\bigl(\gamma,\xi(\gamma)\bigr),
\]
where
\[
\xi(\gamma)=-\sqrt{\Theta(\gamma)+\gamma^2},\]
is the unique minimum, and is nondegenerate. The following properties hold:
\[
\Theta(0)=\Theta_0,
\qquad
0<\Theta(\gamma)<1
\quad(\gamma\geq0).
\]
Recall that $\beta_a<|a|$ by \eqref{eq:beta-a-prop}. Thanks to \eqref{eq:omega-a}, we have\footnote{Sturm-Liouville theory yields that the second eigenvalue $\lambda_2(\gamma_a,\cdot)>1$, since $\gamma_a>0$.}
\begin{equation}\label{eq:half-line-robin-comparison}
\frac{\beta_a}{|a|}
=
\lambda\left(
\gamma_a,\frac{\zeta_a}{\sqrt{|a|}}
\right)
\geq\Theta(\gamma_a).
\end{equation}
It remains to prove that, for any $\gamma\geq0$, we have
\begin{equation}\label{eq:Theta(gamma)}
\Theta(\gamma)\geq \tanh\left(
\operatorname{arctanh}\Theta_0
+\frac12\operatorname{arsinh}\gamma
\right).
\end{equation}
Let $u_\gamma$ be the positive
$L^2(\mathbb R_+)$-normalized ground state at
$\xi(\gamma)$. The following identities hold (see \cite{kachmar2006})
\[
\begin{gathered}
    \Theta'(\gamma)=|u_\gamma(0)|^2,\\
\int_0^\infty
(y+\xi(\gamma))u_\gamma(y)^2\,dy=0,\\
\int_0^\infty
(y+\xi(\gamma))^2u_\gamma(y)^2\,dy
=
\frac{\Theta(\gamma)}2
-\frac{\gamma}{4}\Theta'(\gamma).
\end{gathered}
\]
The proof of \eqref{eq:half-line-kinetic}  yields
\[
\int_0^\infty|u_\gamma'(y)|^2\,dy
=
\frac{\Theta(\gamma)}2
-\frac{3\gamma}{4}\Theta'(\gamma),  \qquad
\]
Moreover, integration by parts gives
\[
\int_0^\infty
(y+\xi(\gamma))u_\gamma(y)u_\gamma'(y)\,dy
=
-\frac{1+\xi(\gamma)\Theta'(\gamma)}{2}.
\]
Thus, by the Cauchy--Schwarz inequality, we write
\[
\frac{
\left(1+\xi(\gamma)\Theta'(\gamma)\right)^2
}{4}
\leq
\left(
\frac{\Theta(\gamma)}2
-\frac{3\gamma}{4}\Theta'(\gamma)
\right)
\left(
\frac{\Theta(\gamma)}2
-\frac{\gamma}{4}\Theta'(\gamma)
\right).
\]
Expanding and using
$\xi(\gamma)^2=\Theta(\gamma)+\gamma^2$, we obtain
\begin{align*}
8\bigl(-\xi(\gamma)-\gamma\Theta(\gamma)\bigr)
\Theta'(\gamma)
&\geq
4\bigl(1-\Theta(\gamma)^2\bigr)
+\bigl(4\Theta(\gamma)+\gamma^2\bigr)
\Theta'(\gamma)^2
\geq
4\bigl(1-\Theta(\gamma)^2\bigr).
\end{align*}
In particular,
$-\xi(\gamma)-\gamma\Theta(\gamma)>0$.
Since
\[
-\xi(\gamma)-\gamma\Theta(\gamma)
=
\sqrt{\Theta(\gamma)+\gamma^2}
-\gamma\Theta(\gamma)
\leq\sqrt{1+\gamma^2},
\]
we obtain
\[
\frac{\Theta'(\gamma)}{1-\Theta(\gamma)^2}
\geq
\frac{1}{2\sqrt{1+\gamma^2}}.
\]
Integrating from $0$ to $\gamma$, we find
\[
\operatorname{arctanh}\Theta(\gamma)
\geq
\operatorname{arctanh}\Theta_0
+\frac12\operatorname{arsinh}\gamma.
\]
The monotonicity of $\tanh$ finishes the proof of \eqref{eq:Theta(gamma)}.
\end{proof}

\begin{remark}\label{rem:Theta(gamma)}
To the best of our knowledge, the lower bound 
\[\operatorname{arctanh}\Theta(\gamma)
-
\operatorname{arctanh}\Theta_0
\geq \frac12\operatorname{arsinh}\gamma\quad (\gamma\geq 0)\]
is not available in the literature, and could be of independent interest.
\end{remark}

We will focus on proving the integral inequality \eqref{eq:spect-ineq-eq} in Lemma~\ref{lem:Da-reduction} above. Thanks to Lemma~\ref{lem:inequalities}, we need an appropriate lower bound on the integral of $\omega^2$ combined with comparison estimates involving the spectral parameters. We will do this in stages, by treating complementary ranges for the parameter $\gamma_a$ introduced in \eqref{eq:gamm-a}. See 
Propositions~\ref{lem:large-gamma-positivity} and \ref{lem:bounded-large-gamma} below. For each $a\in(-1,0)$, one of these propositions applies.\\

We begin with an easy case.

\begin{proposition}\label{lem:large-gamma-positivity}
If $\gamma_a\geq2$, then \eqref{eq:spect-ineq-eq} holds.
\end{proposition}
\begin{proof}
Thanks to \eqref{eq:beta-a-prop}, 
\(
-\frac{\zeta_a}{\sqrt{|a|}}>\gamma_a\). Consequently, by 
\eqref{eq:lemma54-boundary},
\[
2\gamma_a\left(-\frac{\zeta_a}{\sqrt{|a|}}-\gamma_a\right)
<
\left(-\frac{\zeta_a}{\sqrt{|a|}}+\gamma_a\right)
\left(-\frac{\zeta_a}{\sqrt{|a|}}-\gamma_a\right)
=\frac{\beta_a}{|a|}<1.
\]
Using the equation for $\omega$ in \eqref{eq:omega-a}, we obtain, for
$0\leq y\leq\gamma_a$,
\begin{multline*}
\frac{d}{dy}
\left[
e^{\gamma_a y-y^2/2}
\bigl((\gamma_a-y)\omega(y)-\omega'(y)\bigr)
\right]\\
=
e^{\gamma_a y-y^2/2}\omega(y)
\left[
2y\left(-\frac{\zeta_a}{\sqrt{|a|}}-\gamma_a\right)
-1\right]<0.
\end{multline*}
Since $\omega'(0)=\gamma_a\omega(0)$, we obtain
\begin{multline*}
e^{\gamma_a y-y^2/2}
\bigl((\gamma_a-y)\omega(y)-\omega'(y)\bigr)\\
\leq
\Bigl[e^{\gamma_a y-y^2/2}
\bigl((\gamma_a-y)\omega(y)-\omega'(y)\bigr)\Bigr]_{y=0}=0,\end{multline*}
and 
\[(\gamma_a-y)\omega(y)-\omega'(y) \leq 0.\]
Since $\omega>0$, this gives $\bigl(\ln\omega(y)\bigr)'\geq\gamma_a-y$, and integrating from $0$ to $y$ yields $\omega(y)\geq e^{\gamma_a y-y^2/2}\omega(0)$ for $0\leq y\leq \gamma_a$. Since $\omega(0)=1$, we obtain
\begin{equation}\label{eq:large-gamma-mass}
\int_0^\infty\omega(y)^2\,dy
\geq 
e^{\gamma_a^2}\int_0^{\gamma_a}e^{-y^2}\,dy
\geq
e^{\gamma_a^2}\int_0^1(1-y^2)\,dy
=\tfrac23e^{\gamma_a^2}.
\end{equation}
Since $\phi_a'(0)=-\sqrt{|a|}\gamma_a\phi_a(0)$, it follows from \eqref{eq:half-line-mass} that
\[
\frac{\sqrt{|a|}}{\phi_a(0)^2}
\int_0^\infty\phi_a(t)^2\,dt+\int_0^{+\infty}\omega(y)^2dy+\frac{(1+|a|)\zeta_a}{2\beta_a\sqrt{|a|}}\geq \frac{\zeta_a}{2\beta_a\sqrt{|a|}}-\frac{|a|\gamma_a}{2\beta_a}+\tfrac23e^{\gamma_a^2}.\]
It remains to prove that
\begin{equation}\label{eq:large-gamma-threshold}
\frac{\zeta_a}{2\beta_a\sqrt{|a|}}-\frac{|a|\gamma_a}{2\beta_a}+\tfrac23e^{\gamma_a^2}>0\quad\text{for $\gamma_a\geq 2$.}
\end{equation}
Integration by parts yields
\begin{equation}\label{eq:ibp-phi-a}
\beta_a\int_0^{+\infty}\phi_a(t)^2dt
=\int_0^{+\infty}\left(|\phi_a'|^2+(t+\zeta_a)^2\phi_a^2\right)\,dt
-\sqrt{|a|}\gamma_a|\phi_a(0)|^2.
\end{equation}
By the trace and Young inequalities,
\[
\sqrt{|a|}\gamma_a\phi_a(0)^2
\leq
\frac34\int_0^\infty|\phi_a'|^2\,dt
+\frac43|a|\gamma_a^2\int_0^\infty\phi_a^2\,dt,
\]
we obtain
\[
\begin{aligned}
\beta_a\int_0^\infty\phi_a^2\,dt
&\geq
\int_0^\infty
\left(\tfrac14|\phi_a'|^2+(t+\zeta_a)^2\phi_a^2\right)\,dt
-\tfrac43|a|\gamma_a^2\int_0^\infty\phi_a^2\,dt\\
&\geq \tfrac12\Theta_0\int_0^{+\infty}\phi_a^2dt-\tfrac{4}{3}|a|\gamma_a^2\int_0^{+\infty}\phi_a^2dt.
\end{aligned}
\]
Rearranging terms and using $\Theta_0>\tfrac12$ yields
\begin{equation}\label{eq:large-gamma-parameter}
\frac1{|a|}
<
4\frac{\beta_a}{|a|}+\frac{16}{3}\gamma_a^2.
\end{equation}
Moreover, $\gamma_a\geq2$ gives
\[
\tanh\left(\frac12\operatorname{arsinh}\gamma_a\right)
=\frac{\gamma_a}{1+\sqrt{1+\gamma_a^2}}
\geq\frac2{1+\sqrt5}>\frac35.
\]
Using $\Theta_0>1/2$ and \eqref{eq:prop-beta-a-improved}, and the monotonicity of the function $f(x,y)=(x+y)/(1+xy)$ with respect to $x,y\geq 0$, we conclude that
\begin{equation}\label{eq:large-gamma-energy}
\frac{\beta_a}{|a|}
>
\frac{\frac12+\frac35}{1+\frac12\frac35}
=\frac{11}{13}>\frac45.
\end{equation}
Combining 
\eqref{eq:large-gamma-parameter} and
\eqref{eq:large-gamma-energy}, we have
\[
\frac{-\zeta_a}{2\beta_a\sqrt{|a|}}
+\frac{|a|\gamma_a}{2\beta_a}<
\left(2+\frac{10}{3}\gamma_a^2\right)
\frac{-\zeta_a}{\sqrt{|a|}}+\frac58\gamma_a.
\]
Since $\beta_a<|a|$,
\[
\frac{-\zeta_a}{\sqrt{|a|}}
=\sqrt{\gamma_a^2+\frac{\beta_a}{|a|}}
<\gamma_a+\frac1{2\gamma_a}.
\]
Thus, for $\gamma_a\geq2$, 
\begin{equation}
\frac{-\zeta_a}{2\beta_a\sqrt{|a|}}
+\frac{|a|\gamma_a}{2\beta_a}<
\frac{10}{3}\gamma_a^3+\frac{103}{24}\gamma_a
+\frac1{\gamma_a}<\frac92\gamma_a^3<\frac23e^{\gamma_a^2}, 
\end{equation}
thereby proving \eqref{eq:large-gamma-threshold}.
\end{proof}

The next proposition deals with the case $0<\gamma_a<2$.
\begin{proposition}\label{lem:bounded-large-gamma}
If $0<\gamma_a<2,$ then \eqref{eq:spect-ineq-eq} holds.
\end{proposition}
The proof relies on representing $\omega$ via the Green's kernel of  the operator $(\partial_y^2+1)^{-1}$ on $\R_+$ with homogeneous boundary conditions, $u(0)=0$ and $u'(0)=0$. More precisely,
\begin{equation}\label{eq:omega-kernel}
\omega(y)=g_{\gamma_a}(y)+\int_0^{y}\sin(y-t)\left(\left(t+\tfrac{\zeta_a}{\sqrt{|a|}}\right)^2+1-\tfrac{\beta_a}{|a|}\right)\omega(t)dt,
\end{equation}
where, for a given $\gamma>0,$  
\[g_\gamma(y):=\cos y+\gamma\sin y\quad \text{ solves $\begin{cases}
    g_\gamma''+g_\gamma=0,\\
    g_\gamma(0)=1,g_\gamma'(0)=\gamma.
\end{cases}$} \]
We will use the following rigorous bound from \cite{Bo07}, \begin{equation}\label{eq:Theta*}
\Theta_0>\Theta_*:=0.59.
\end{equation}
For  $\theta\in(0,1)$, $\ell>0$ and $\gamma>0$, we introduce the function $H_{\theta,\ell}(\cdot;\gamma)$ on $(0,1]$ defined as follows
\begin{multline}\label{eq:H-unified}
H_{\theta,\ell}(x;\gamma)=\frac{P^2}{G}+\Bigl(\sqrt{1+\gamma^2}-\sqrt{x+\gamma^2}\Bigr)K\\
-\frac{\bigl(x+\gamma^2/\theta\bigr)}{2x\,\Theta_*\sqrt{1-\theta}}\sqrt{x+\gamma^2}
-\frac{\bigl(4\gamma-\sqrt{\Theta_*+\gamma^2}\bigr)_+}{6x},
\end{multline}
where the constants $P=P_{\gamma,\ell}$ and $K=K_{\gamma,\ell}$ are 
\begin{equation}\label{eq:def-P,K}
P:=A+B\sqrt{1+\gamma^2}+G,\qquad K:=-\frac{2BP}{G},
\end{equation}
with
\begin{equation}\label{eq:def-G}
\begin{gathered}
A:=\int_0^\ell\!\!\int_0^y g_\gamma(y)\sin(y-t)(1+\gamma^2+t^2)g_\gamma(t)\,dt\,dy,\\
B:=-2\int_0^\ell\!\!\int_0^y t\,g_\gamma(y)\sin(y-t)g_\gamma(t)\,dt\,dy,\\
G:=\int_0^\ell g_\gamma^2\,dy.\\
\end{gathered}
\end{equation}
With this notation, we derive a lower bound of the integral in \eqref{eq:spect-ineq-eq}.
\begin{lemma}\label{lem:oscillatory-criterion}
Suppose that $0<\ell\leq\frac\pi2+\arctan\gamma_a$ and $0<\theta<1$. Then,
\[
\frac{\sqrt{|a|}}{\phi_a(0)^2}\int_0^\infty\phi_a^2\,dt+\int_0^\infty\omega^2\,dy+\frac{(1+|a|)\zeta_a}{2\beta_a\sqrt{|a|}}
\ \geq\ H_{\theta,\ell}\Bigl(\frac{\beta_a}{|a|};\gamma_a\Bigr).
\]
\end{lemma}

\begin{proof}
For simplicity, we write $\gamma=\gamma_a$ and $g=g_\gamma$. We also introduce
\begin{equation}\label{eq:def-X,Z,s}
X:=\frac{\beta_a}{|a|}\in(\Theta_0,1), \quad Z:=-\frac{\zeta_a}{\sqrt{|a|}}=\sqrt{\gamma^2+X},\quad s:=\sqrt{1+\gamma^2}.\end{equation}
Note that we have used \eqref{eq:beta-a-prop} to write $\Theta_0<X<1$. Also,   $Z^2=\gamma^2+X$ holds by \eqref{eq:lemma54-boundary}. In particular, we have $\gamma<Z<s$.

\paragraph{\it Comparison with $g$.}
Introducing  the nonnegative weight term,
\[
W(t):=(t-Z)^2+1-X=1+\gamma^2+t^2-2Zt\ \geq0,
\]
and the operator 
\begin{equation}\label{eq:def-Tf}
Tf\,(y):=\int_0^y\sin(y-t)W(t)f(t)\,dt,
\end{equation}
the formula in \eqref{eq:omega-kernel} reads
\begin{equation}\label{eq:omega-kernel*}\omega=g+T\omega.
\end{equation}
The hypothesis on $\ell$ guarantees  that   $\sin(y-t)\geq0$  for $0\leq t\leq y\leq\ell$, and $g(y)\geq0$ on $[0,\ell]$. Since $\omega>0$, \eqref{eq:omega-kernel*} gives 
\[Tg\geq 0,\quad \omega\geq g+Tg\geq0\quad\text{on $[0,\ell]$.}\]

\paragraph{\it Mass of $\omega$.}
We have 
\[
\int_0^\infty\omega^2\,dy\ \geq\ \int_0^\ell(g+Tg)^2\,dy\ \geq\ \frac{(G+C)^2}{G},
\]
where $G$ is introduced in \eqref{eq:def-G} and
\[C:=\int_0^\ell g\,Tg\,dy\geq 0 \quad\text{satisfies $C^2\leq G\int_0^\ell (Tg)^2dy$}\]
by the Cauchy--Schwarz inequality. 
With $A\geq 0$ and $B\leq 0$ as in \eqref{eq:def-G}, we have 
\[\begin{gathered}
A+Bs=\int_0^\ell\!\!\int_0^y g(y)\sin(y-t)(t-s)^2g(t)\,dt\,dy\geq0,\\
G+C=P-(s-Z)B\geq P\geq G.
\end{gathered}\]
Thus,
\[
\int_0^\infty\omega^2\,dy\ \geq\ \frac{P^2-2BP(s-Z)}{G}=\frac{P^2}{G}+(s-Z)K,
\]
and $K$ from \eqref{eq:def-P,K} satisfies
\begin{equation}\label{eq:K-geq-0}
K\geq 0.
\end{equation}

\paragraph{\it Mass of $\phi_a$.}
Since $\phi_a'(0)=-\sqrt{|a|}\gamma\phi_a(0)$, we infer from \eqref{eq:half-line-mass} 
\[
\frac{\sqrt{|a|}}{\phi_a(0)^2}\int_0^\infty\phi_a^2\,dt\geq\frac{2(Z-\gamma)}{3X}.
\]
Combining this and the lower bound on the mass of $\omega$, and using the identity $\frac{(1+|a|)(-\zeta_a)}{2\beta_a\sqrt{|a|}}=\frac{Z}{2|a|X}+\frac{Z}{2X}$, we obtain that
\begin{multline}\label{eq:proof-modulo-a}
\frac{\sqrt{|a|}}{\phi_a(0)^2}\int_0^\infty\phi_a^2\,dt+\int_0^\infty\omega^2\,dy+\frac{(1+|a|)\zeta_a}{2\beta_a\sqrt{|a|}}\\
\geq \frac{P^2}{G}+(s-Z)K-\frac{Z}{2|a|X}-\frac{4\gamma-Z}{6X}.
\end{multline}

\paragraph{\it Bound on $1/|a|$.}
Since $Z=\sqrt{X+\gamma^2}$ and $X\geq \Theta_0$, we get by \eqref{eq:Theta*},
\[-\frac{Z}{2|a|X}-\frac{4\gamma-Z}{6X}\geq -\frac{\sqrt{X+\gamma^2}}{2|a|X}-\frac{4\gamma-\sqrt{\Theta_*+\gamma^2}}{6X}.\]
In light of \eqref{eq:proof-modulo-a}, it remains to prove that
\[\frac1{|a|}<\frac{X+\gamma^2/\theta}{\Theta_*\sqrt{1-\theta}}.\]
This follows in a straightforward manner. In fact, by the trace and Young inequalities,
\[
\sqrt{|a|}\gamma\phi_a(0)^2\leq\theta\int_0^\infty|\phi_a'|^2\,dt+\frac{|a|\gamma^2}{\theta}\int_0^\infty\phi_a^2\,dt.
\]
Inserting this into the integration by parts formula \eqref{eq:ibp-phi-a},  and using the dilation $\tau=(1-\theta)^{-1/4}t$, we get 
\[\beta_a\geq\sqrt{1-\theta}\,\Theta_0-\frac{|a|\gamma^2}{\theta}.\] 
Dividing by $|a|$, we obtain
\[
\frac1{|a|}\leq \frac{X+\gamma^2/\theta}{\Theta_0\sqrt{1-\theta}}.
\]
To conclude, we use that $\Theta_0>\Theta_*$ by \eqref{eq:Theta*}.
\end{proof}

\begin{remark}[Choice of $\theta$]\label{rem:oscillatory-criterion}
The parameter $\theta$ only enters when bounding $1/|a|$ from above. Optimizing, we  minimize
\[\theta\mapsto \frac{X+\gamma^2/\theta}{\Theta_0\sqrt{1-\theta}}\]
on $(0,1)$. The critical point equation (in $\theta$) is
\[X\theta^2+3\gamma^2\theta-2\gamma^2=0\]
whose solution depends on $X$ (hence on $a$). To avoid dependence on $a$, we choose $\theta=\frac{c\gamma}{1+c\gamma}$, with $c$ a positive constant. For $\gamma$ sufficiently small, this choice matches the critical point when $c\sim\sqrt{2/X}$. Knowing that $0.59<X<1$, we obtain that $1.41<c<1.85$. The simple choice $c=\frac32$ lies in this range and it will be sufficient for our proof.  
Moreover, it corresponds to the exact optimizer when $X=\frac{(4-3\gamma)(2+3\gamma)}{9}$.
\end{remark}

\begin{proof}[Proof of Proposition~\ref{lem:bounded-large-gamma}]
For simplicity, we write $\gamma=\gamma_a$ and  $s=\sqrt{1+\gamma^2}$. We choose
\[
\ell:=\frac\pi2+\arctan\gamma\quad\text{and}\quad \theta:=\frac{3\gamma}{2+3\gamma}.
\]
By Lemma~\ref{lem:Da-reduction} and Lemma~\ref{lem:oscillatory-criterion}, it suffices to prove that
\begin{equation}\label{eq:H-positive}
H_{\theta,\ell}(X;\gamma)>0,\qquad\text{ where $X=\frac{\beta_a}{|a|}\in(\Theta_0,1)$.}
\end{equation}
We will refine the bound $X\geq \Theta_0$. Recall that $\Theta_0>\Theta_*$. By \eqref{eq:prop-beta-a-improved} and the monotonicity of $f(x,y)=(x+y)/(1+xy)$ on $[0,1)^2$, we have
\begin{equation}\label{eq:def-eta-gamma}
X\ \geq\ f\Bigl(\Theta_*,\frac{\gamma}{1+s}\Bigr)=\eta(\gamma)
\quad\text{where $\eta(\gamma):=\frac{59(1+s)+100\gamma}{100(1+s)+59\gamma}$.}
\end{equation}
In the variable $t=\sqrt{x+\gamma^2}>\gamma$, we have
\[
\begin{aligned}
H_{\theta,\ell}(x;\gamma)={}&\frac{P^2}{G}+(s-t)K
-\frac{1}{2\Theta_*\sqrt{1-\theta}}\Bigl(t+\frac{\gamma^2}{\theta}\,\frac{t}{t^2-\gamma^2}\Bigr)\\
&-\frac{\bigl(4\gamma-\sqrt{\Theta_*+\gamma^2}\bigr)_+}{6}\,\frac{1}{t^2-\gamma^2},
\end{aligned}
\]
where $K\geq0$ by \eqref{eq:K-geq-0}. Note that the functions $t\mapsto\frac{t}{t^2-\gamma^2}$ and $t\mapsto\frac1{t^2-\gamma^2}$ are convex on $(\gamma,\infty)$, thus
\[t\mapsto H_{\theta,\ell}(t^2-\gamma^2;\gamma)=H_{\theta,\ell}(x;\gamma)\quad\text{is concave.}\]
Since $X\in[\eta(\gamma),1)$, it remains to prove that
\begin{equation}\label{eq:endpoints}
H_{\theta,\ell}(1;\gamma)>0\quad\text{and}\quad H_{\theta,\ell}(\eta(\gamma);\gamma)>0,
\end{equation}
and  \eqref{eq:H-positive} follows from the concavity.\medskip

\paragraph{\bf Explicit expression and extension at $\gamma=0$.}
With our choice of $\theta$,
\[
\frac{\gamma^2}{\theta}=\frac{\gamma(2+3\gamma)}{3},\qquad \frac1{\sqrt{1-\theta}}=\sqrt{\frac{2+3\gamma}{2}}.
\] 
By Lemma~\ref{lem:GAB}, with $s=\sqrt{1+\gamma^2}$ and $\ell=\frac{\pi}{2}+\arctan\gamma$, the coefficients in $H_{\theta,\ell}$ are given as follows
\[\begin{gathered}
    P=\frac{s^2}{12}\,\ell^3-\frac{s^3}{4}\,\ell^2+\Bigl(\frac{6\gamma^4+11\gamma^2+7}{16}+\frac{\gamma s}{4}\Bigr)\ell+\frac{6\gamma^3+9\gamma+8s}{16},\\
    K=\frac{(s^2\ell^2-\gamma\ell-2)\,P}{2G},\quad G=\frac{s^2\ell+\gamma}{2}.
\end{gathered}
\]
Hence $\gamma\mapsto H_{\theta,\ell}(1;\gamma)$ and $\gamma\mapsto H_{\theta,\ell}(\eta(\gamma);\gamma)$ are explicit expressions in $\gamma$, $\arctan\gamma$, $\pi$, and square roots, which extend continuously to $\gamma=0$. Thus, the endpoint inequalities involve explicit functions. They can be verified by computer-assisted interval arithmetic for all $0\leq \gamma\leq 2$. Graphs for these functions are given in Figure~\ref{fig:H}.
\begin{figure}[ht]
\centering
\begin{minipage}{0.42\textwidth}
\centering
\includegraphics[width=\textwidth]{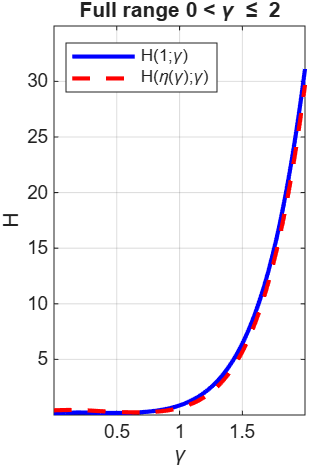}
\end{minipage}
\hfill
\begin{minipage}{0.42\textwidth}
\centering
\includegraphics[width=\textwidth]{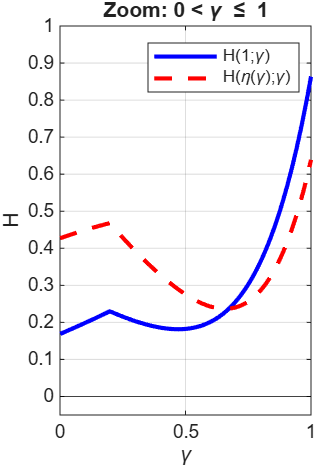}
\end{minipage}
\caption{The functions $\gamma\mapsto H_{\theta,\ell}(1;\gamma)$ (solid) and $\gamma\mapsto H_{\theta,\ell}(\eta(\gamma);\gamma)$ (dashed), for $\ell=\frac\pi2+\arctan\gamma$ and $\theta=\frac{3\gamma}{2+3\gamma}$, on $0<\gamma\leq2$ (left) and $0<\gamma\leq1$ (right), where both functions attain their minima. The kink at $\gamma=\sqrt{59/1500}\approx0.198$ comes from the positive part in \eqref{eq:H-unified}. Positivity, suggested by the figure, is proved by the interval-arithmetic computation in the proof of Proposition~\ref{lem:bounded-large-gamma}; see Appendix~\ref{app:code}.}
\label{fig:H}
\end{figure}
\medskip

\paragraph{\bf Computer-assisted endpoint inequalities.}
We verify \eqref{eq:endpoints} for all $\gamma\in[0,2]$ by interval arithmetic with outward rounding, using the Python library \texttt{mpmath} with $40$ digits; the code is reproduced in Appendix~\ref{app:code}, and $\Theta_*=\frac{59}{100}$ is entered as an exact rational. Precisely, we cover $[0,2]$ by repeated bisection and compute, on each subinterval, a lower bound of the two functions above, where the positive part $(\cdot)_+$ is replaced by its upper bound, accepting the subinterval as soon as this lower bound is positive. For $x=1$ (respectively $x=\eta(\gamma)$), $117$ (respectively $126$) subintervals of lengths between $2^{-7}$ and $2^{-4}$ suffice. Thus \eqref{eq:endpoints} holds, and the proof is complete.
\end{proof}

\subsection*{Acknowledgements} A.K. is partially supported by AUB URB grant (award no. 104752,
project 28565). The authors would like to thank M. Sundqvist for the helpful comments. The authors acknowledge  Majd Abou Rafeh for verifying the  computations of Appendix~\ref{app:identities} in Python's SymPy, for checking the code in Appendix~\ref{app:code}, for independently reproducing the computation with a different interval library, and for producing the figure in Section~\ref{sec:sp-inequality}.

\subsection*{Declaration on the use of AI tools.}
The authors used Claude (Anthropic) as an assistant. It checked the computations, helped draft and simplify parts of the text and of the proofs, explored numerically the choice of parameters in Section~\ref{sec:sp-inequality}, and wrote the interval-arithmetic code in Appendix~\ref{app:code}. The authors take full responsibility for the paper.

\appendix

\section{Coefficients of the function $H_{\theta,\ell}$}\label{app:identities}

\begin{lemma}\label{lem:GAB}
Let $\gamma>0$, $s=\sqrt{1+\gamma^2}$, and $\ell=\frac\pi2+\arctan\gamma$. Let $A,B$ and $G$ be as in \eqref{eq:def-G}. Then,
\[
\begin{gathered}
G=\frac{s^2\ell+\gamma}{2},\\
B=-\frac{s^2\ell^2}{4}+\frac{\gamma\ell}{4}+\frac12,\\
A=\frac{s^2\ell^3}{12}+\frac{(6\gamma^4+3\gamma^2-1)\ell}{16}+\frac{\gamma(6\gamma^2+1)}{16}.
\end{gathered}
\]
\end{lemma}

\begin{proof}~\\

\medskip\noindent{\it Step 1.}
Let $\alpha:=\arctan\gamma\in(0,\frac\pi2)$, so that $\cos\alpha=\frac1s$ and $\sin\alpha=\frac\gamma s$. Then $g_\gamma(y)=\cos y+\gamma\sin y$ can be expressed as follows
\[
g_\gamma(y)=\cos y+\gamma\sin y=s\,(\cos y\cos\alpha+\sin y\sin\alpha)=s\cos(y-\alpha).
\]
In particular $g_\gamma\geq0$ on $[0,\ell]$ and $g_\gamma(\ell)=0$. From $2\ell=\pi+2\alpha$ we get
\begin{equation}\label{eq:c-sigma}
c:=\cos 2\ell=-\cos2\alpha=\frac{\gamma^2-1}{s^2},\qquad
\sigma:=\sin2\ell=-\sin2\alpha=-\frac{2\gamma}{s^2}.
\end{equation}

\medskip\noindent{\it Step 2 (evaluation of $G$).}
Substituting $v=\ell-y$ and using $\cos(y-\alpha)=\cos(\frac\pi2-v)=\sin v$ gives
\[
G=\int_0^\ell g_\gamma^2\,dy=s^2\int_0^\ell\sin^2v\,dv=s^2\Bigl(\frac\ell2-\frac{\sin2\ell}{4}\Bigr)=\frac{s^2\ell}{2}+\frac\gamma2,
\]
by \eqref{eq:c-sigma}.

\medskip\noindent{\it Step 3 (reduction of $A$ and $B$ to single integrals).}
By Fubini's theorem, for every continuous $f$,
\[
\int_0^\ell\!\!\int_0^y g_\gamma(y)\sin(y-t)f(t)\,dt\,dy=\int_0^\ell f(t)\,k(t)\,dt,\]
where
\[
k(t):=\int_t^\ell g_\gamma(y)\sin(y-t)\,dy .
\]
We compute $k$. Put $u=y-\alpha$ and $w=t-\alpha$, so that $u$ runs over $[w,\frac\pi2]$. Using $\cos u\,\sin(u-w)=\frac12\bigl[\sin(2u-w)-\sin w\bigr]$,
\[
\begin{aligned}
k(t)&=\frac s2\int_w^{\pi/2}\bigl[\sin(2u-w)-\sin w\bigr]\,du=\frac s2\Bigl[-\frac{\cos(2u-w)}{2}-u\sin w\Bigr]_{u=w}^{u=\pi/2}\\
&=\frac s2\Bigl[-\frac{\cos(\pi-w)}{2}-\frac\pi2\sin w+\frac{\cos w}{2}+w\sin w\Bigr]\\
&=\frac s2\Bigl[\cos w-\bigl(\tfrac\pi2-w\bigr)\sin w\Bigr].
\end{aligned}
\]
Now set $v:=\ell-t=\frac\pi2-w\in[0,\ell]$ for $t\in[0,\ell]$. Then $\cos w=\sin v$, $\sin w=\cos v$, and
\[
k(t)=\frac s2\bigl[\sin v-v\cos v\bigr],\qquad
g_\gamma(t)=s\cos w=s\sin v.
\]
Hence
\[
\begin{gathered}g_\gamma(t)\,k(t)=\frac{s^2}{2}\bigl[\sin^2v-v\sin v\cos v\bigr]=\frac{s^2}{4}\,\varphi(v),\\
\varphi(v):=1-\cos2v-v\sin2v .
\end{gathered}\]
Define the moments
\[
M_j:=\int_0^\ell v^j\varphi(v)\,dv,\qquad j=0,1,2 .
\]
Since $t=\ell-v$ and $1+\gamma^2=s^2$, the above gives
\begin{equation}\label{eq:AB-moments}
\begin{gathered}
B=-2\int_0^\ell t\,g_\gamma k\,dt=-\frac{s^2}{2}\bigl(\ell M_0-M_1\bigr),\\
A=\int_0^\ell(s^2+t^2)\,g_\gamma k\,dt=\frac{s^2}{4}\Bigl[(s^2+\ell^2)M_0-2\ell M_1+M_2\Bigr].
\end{gathered}
\end{equation}

\medskip\noindent{\it Step 4 (evaluation of moments).}
Note that
\[
M_j=\frac{\ell^{j+1}}{j+1}-C_j-S_{j+1},
\]
where
\[C_j=\int_0^\ell v^j\cos2v\,dv,\quad S_j:=\int_0^\ell v^j\sin2v\,dv.\]
Integrating by parts, and using $c=\cos2\ell$, $\sigma=\sin2\ell$, we obtain
\[
\begin{gathered}
C_j=\frac{\ell^j\sigma}{2}-\frac j2S_{j-1},\qquad
S_j=-\frac{\ell^jc}{2}+\frac j2C_{j-1}\ (j\geq1),\\
C_0=\frac\sigma2,\quad S_0=\frac{1-c}{2}.
\end{gathered}
\]
The recursion gives successively
\[
\begin{aligned}
S_1&=-\frac{\ell c}{2}+\frac\sigma4,\\
C_1&=\frac{\ell\sigma}{2}-\frac{1-c}{4},\\
S_2&=-\frac{\ell^2c}{2}+C_1=-\frac{\ell^2c}{2}+\frac{\ell\sigma}{2}-\frac{1-c}{4},\\
C_2&=\frac{\ell^2\sigma}{2}-S_1=\frac{\ell^2\sigma}{2}+\frac{\ell c}{2}-\frac\sigma4,\\
S_3&=-\frac{\ell^3c}{2}+\frac32C_2=-\frac{\ell^3c}{2}+\frac{3\ell^2\sigma}{4}+\frac{3\ell c}{4}-\frac{3\sigma}{8}.
\end{aligned}
\]
Therefore
\[
\begin{aligned}
M_0&=\ell-C_0-S_1=\ell\Bigl(1+\frac c2\Bigr)-\frac{3\sigma}{4},\\
M_1&=\frac{\ell^2}{2}-C_1-S_2=\frac{\ell^2(1+c)}{2}-\ell\sigma+\frac{1-c}{2},\\
M_2&=\frac{\ell^3}{3}-C_2-S_3=\ell^3\Bigl(\frac13+\frac c2\Bigr)-\frac54\ell^2\sigma-\frac54\ell c+\frac{5\sigma}{8}.
\end{aligned}
\]
Inserting \eqref{eq:c-sigma}, and using $1+\frac c2=\frac{3\gamma^2+1}{2s^2}$, $1+c=\frac{2\gamma^2}{s^2}$, $1-c=\frac{2}{s^2}$, and $\frac13+\frac c2=\frac{5\gamma^2-1}{6s^2}$, we obtain
\[
\begin{aligned}
s^2M_0&=\frac{\ell(3\gamma^2+1)+3\gamma}{2},\\
s^2M_1&=\gamma^2\ell^2+2\gamma\ell+1=(\gamma\ell+1)^2,\\
s^2M_2&=\frac{(5\gamma^2-1)\ell^3}{6}+\frac52\gamma\ell^2-\frac54(\gamma^2-1)\ell-\frac{5\gamma}{4}.
\end{aligned}
\]

\medskip\noindent{\it Step 5 (evaluation of $A$ and $B$).}
By \eqref{eq:AB-moments},
\[\begin{aligned}
B&=-\frac12\Bigl[\frac{\ell^2(3\gamma^2+1)+3\gamma\ell}{2}-(\gamma\ell+1)^2\Bigr]\\
&=-\frac12\Bigl[\frac{(\gamma^2+1)\ell^2}{2}-\frac{\gamma\ell}{2}-1\Bigr]
=-\frac{s^2\ell^2}{4}+\frac{\gamma\ell}{4}+\frac12 .
\end{aligned}\]
By \eqref{eq:AB-moments},
\[
A=\frac14\Bigl[(s^2+\ell^2)\,s^2M_0-2\ell\,s^2M_1+s^2M_2\Bigr].
\]
Expanding the first term,
\[
(s^2+\ell^2)\,s^2M_0=\frac{(3\gamma^2+1)}{2}\ell^3+\frac{3\gamma}{2}\ell^2+\frac{s^2(3\gamma^2+1)}{2}\ell+\frac{3\gamma s^2}{2},
\]
and the second term is $-2\ell s^2M_1=-2\gamma^2\ell^3-4\gamma\ell^2-2\ell$. Collecting powers of $\ell$ in the bracket, the coefficients are
\[
\begin{aligned}
\ell^3:&\quad \frac{3\gamma^2+1}{2}-2\gamma^2+\frac{5\gamma^2-1}{6}=\frac{9\gamma^2+3-12\gamma^2+5\gamma^2-1}{6}=\frac{s^2}{3},\\
\ell^2:&\quad \frac{3\gamma}{2}-4\gamma+\frac{5\gamma}{2}=0,\\
\ell^1:&\quad \frac{s^2(3\gamma^2+1)}{2}-2-\frac54(\gamma^2-1)=\frac{6\gamma^4+3\gamma^2-1}{4},\\
\ell^0:&\quad \frac{3\gamma s^2}{2}-\frac{5\gamma}{4}=\frac{\gamma(6\gamma^2+1)}{4}.
\end{aligned}
\]
Hence
\[
\begin{aligned}
A&=\frac14\Bigl[\frac{s^2\ell^3}{3}+\frac{(6\gamma^4+3\gamma^2-1)\ell}{4}+\frac{\gamma(6\gamma^2+1)}{4}\Bigr]\\
&=\frac{s^2\ell^3}{12}+\frac{(6\gamma^4+3\gamma^2-1)\ell}{16}+\frac{\gamma(6\gamma^2+1)}{16}.
\end{aligned}
\]
\end{proof}
%%%%%%%%%%%%%%
%%%%%%%%%%%%%%
%%%%%%%%%%%%%%
\section{Code for the endpoint inequalities}
\label{app:code}

This appendix contains the code used to verify \eqref{eq:endpoints}, for all $\gamma\in[0,2]$, with $\ell=\frac\pi2+\arctan\gamma$ and $\theta=\frac{3\gamma}{2+3\gamma}$. It uses interval arithmetic with outward rounding (the Python library \texttt{mpmath}, with $40$ digits). The interval $[0,2]$ is bisected repeatedly, and a subinterval is accepted as soon as the computed lower bound of $H_{\theta,\ell}$ on it is positive; the positive part $(\cdot)_+$ is replaced by its upper bound. The constant $\Theta_*=\frac{59}{100}$ is entered as an exact rational.

\begin{verbatim}
from mpmath import iv, mpf

iv.dps = 40
TH = iv.mpf(59) / 100                      # Theta_* = 0.59

def H_lower_bound(lo, hi, endpoint):
    """Lower bound of H(x; gamma) for gamma in [lo, hi].
    endpoint = 'one': x = 1;  endpoint = 'eta': x = eta(gamma)."""
    g = iv.mpf([lo, hi])
    ell = iv.pi / 2 + iv.atan2(g, iv.mpf(1))        # pi/2 + arctan(gamma)
    s2 = 1 + g * g
    s = iv.sqrt(s2)
    G = (s2 * ell + g) / 2
    A = s2 * ell**3 / 12 + (6 * g**4 + 3 * g * g - 1) * ell / 16 \
        + g * (6 * g * g + 1) / 16
    B = -s2 * ell * ell / 4 + g * ell / 4 + iv.mpf(1) / 2
    P = G + A + B * s
    K = -2 * B * P / G
    root = iv.sqrt((2 + 3 * g) / 2)        # 1/sqrt(1 - theta)
    g2_over_theta = g * (2 + 3 * g) / 3    # gamma^2 / theta
    plus = 4 * g - iv.sqrt(TH + g * g)
    plus_upper = max(plus.b, mpf(0))       # upper bound of the positive part
    if endpoint == 'one':
        x = iv.mpf(1); z = s
    else:
        x = (59 * (1 + s) + 100 * g) / (100 * (1 + s) + 59 * g)
        z = iv.sqrt(x + g * g)
    value = (P * P / G + K * (s - z)
             - (x + g2_over_theta) * z * root / (2 * TH * x)
             - iv.mpf(plus_upper) / (6 * x))
    return value.a                         # lower endpoint of the enclosure

def certify(lo, hi, endpoint, stats):
    if H_lower_bound(lo, hi, endpoint) > 0:
        stats.append(hi - lo)
        return True
    if hi - lo < mpf(2) ** (-30):
        return False
    mid = (lo + hi) / 2
    return certify(lo, mid, endpoint, stats) and certify(mid, hi, endpoint, stats)

for endpoint in ('one', 'eta'):
    stats = []
    ok = certify(mpf(0), mpf(2), endpoint, stats)
    print(endpoint, ok, len(stats), float(min(stats)), float(max(stats)))
\end{verbatim}

Running the code (after \texttt{pip install mpmath}) prints
\begin{verbatim}
one True 117 0.0078125 0.0625
eta True 126 0.0078125 0.0625
\end{verbatim}
that is, for each of the two endpoints, whether the verification succeeded, the number of subintervals, and the smallest and largest subinterval lengths.

\end{document}